\documentclass[twocolumn,aps,prd,showpacs,nofootinbib,superscriptaddress,floatfix]{revtex4-2}
\usepackage{amsmath,amsfonts,amssymb}
\usepackage{graphicx}
\usepackage[usenames]{color}
\usepackage[citecolor=blue,urlcolor=magenta,colorlinks=True]{hyperref}
\usepackage{bm}

\usepackage{mathtools}

\makeatletter
\def\l@subsubsection#1#2{}
\makeatother

\newcommand{\dee}{\mathrm{d}}
\newcommand{\ket}[1]{|#1\rangle}
\newcommand{\bra}[1]{\langle#1|}

\newcommand{\mrm}[1]{\mathrm{#1}}
\def\prd{Phys. Rev. D}
\def\jcap{JCAP}

\def\aap{A\&A}
\newcommand{\physrep}{Phys.\ Rep.}

\renewcommand{\Re}{\mathrm{Re}\,}
\renewcommand{\Im}{\mathrm{Im}\,}

\DeclareMathOperator{\csch}{csch}
\DeclareMathOperator{\sech}{sech}

\usepackage{xcolor}

\begin{document}

\title{On the Observability of a Covariant Natural UV Cutoff in Primordial Power Spectra}

\author{Robin Y. Wen}
\email{ywen@caltech.edu}
\affiliation{California Institute of Technology, Pasadena, California 91125, USA}

\author{Aidan Chatwin-Davies}
\email{aidan.chatwindavies@uri.edu}
\affiliation{Department of Physics, University of Rhode Island, Kingston, RI 02881, USA}
\affiliation{Brown Center for Theoretical Physics and Innovation, Brown University, Providence, RI 02912, USA}

\author{Achim Kempf}
\email{akempf@pitp.ca}
\affiliation{Department of Applied Mathematics, University of Waterloo, Waterloo, ON N2L 3G1, Canada}
\affiliation{Department of Physics, University of Waterloo, Waterloo, ON N2L 3G1, Canada}
\affiliation{Institute for Quantum Computing, University of Waterloo, Waterloo, ON N2L 3G1, Canada}

\begin{abstract}
We assess the constraints that data from observations of the Cosmic Microwave Background may place on the energy scale of a quantum gravity-motivated covariant natural ultraviolet (UV) cutoff. The UV cutoff is in the form of a covariant bandlimit for fields, restricting the fields' information density in spacetime.
Maintaining covariance is technically involved but ensures that the predicted correction due to UV physics is free of artifacts due to a breaking of local Lorentz invariance. Maintaining covariance furthermore results in a more favorable scaling of the overall size of the correction with the ratio of the UV cutoff and Hubble scales.
Our main finding is a surprisingly large effective robustness of primordial observables to the UV cutoff, even as the cutoff is allowed to approach---and even fall below---the Hubble scale.
We identify the source of this robustness and find mechanisms through which this robustness may weaken and thereby open the door to potentially testable new insights about the interplay of inflation and quantum gravity.
\end{abstract}

\maketitle

\tableofcontents

\section{Introduction}\label{sec:intro}

During the inflationary epoch, the Hubble scale was significantly closer to the Planck scale than at any later point in cosmic history.
Moreover, the quantum fluctuations that seeded observationally relevant perturbations originated at wavelengths much shorter than the inflationary Hubble scale, potentially approaching the scale of unknown quantum gravitational physics. It is therefore possible that quantum gravity has left measurable imprints on primordial cosmological perturbations, which can be probed through observations of the cosmic microwave background (CMB) and large-scale structure \cite{Chluba:2015bqa,Slosar:2019gvt}. This prospect is particularly exciting given the difficulty of measuring quantum gravitational effects; lack of experimental guidance is among the chief impediments to identifying a definitive theory of quantum gravity. 

Here, we model the effect of quantum gravity through a natural ultraviolet (UV) cutoff.
In contrast to a technical cutoff, which is used to regulate divergences, a natural cutoff arises on physical grounds.
In particular, when coupled to gravity, a quantum field theory should come with a natural UV cutoff due to the anticipated breakdown of smooth spacetime on sufficiently small scales \cite{95Garay,13Hossenfelder}.
When implemented within cosmological perturbation theory, such a cutoff then results in corrections to primordial observables which we may constrain through present-day observations.

There is a rich body of literature exploring the imprints of Planck-scale UV cutoffs and other modifications of short-distance physics on primordial power spectra that can be probed through observations of the CMB \cite{Padmanabhan:1988jp,Padmanabhan:1988se,
Jacobson:1999zk,Kempf:2000ac,01Martin,
BrandenbergerMartin2001,Niemeyer2001,
Brandenberger:2001zqv,Easther:2001fi,
Kempf:2001fa,Easther:2001fz,
Brandenberger:2002hs,Easther2002,02Danielsson,
Brandenberger:2004kx,Sriramkumar:2004pj,
Greene2005,Shiu_2005,Easther:2005yr,
Tawfik:2015rva,Ali:2015ola,Skara:2019uzz,
Frob:2012ui,Frob:2014cza,Kaloper2002,Cielo:2022vmo,Cheraghchi:2023mjz,Elgaroy:2003gq,Martin:2003sg,Hamann:2008yx}.
However, the majority of previous analyses have worked with \emph{hard} ultraviolet cutoffs---such as short-distance cutoffs or large-momentum cutoffs---which are not relativistically covariant.
In comparison, in previous work, we have taken great care to implement a natural UV cutoff covariantly \cite{17Chatwin-Davies,22Chatwin-Davies_Letter,23Chatwin-Davies}, for two principal reasons.

On one hand, predicted imprints that stem from a hard cutoff convolve the signatures of two different effects; namely, the signature of short-distance physics, but also the signature of breaking relativistic covariance at the level of the theory (and not just the state).
Second, whether a UV cutoff is covariant or not can have critical consequences for the observability of the signal.
In particular, the overall size of a cutoff-induced correction to inflationary primordial power spectra is controlled by the dimensionless ratio of the two relevant scales: the cutoff scale, $\Omega$, and the inflationary Hubble scale, $H$.
The overall amplitude scales like $\sigma^\alpha$, where $\sigma = H/\Omega$ and where $\alpha$ is in general model-dependent; hard UV cutoffs tend to predict $\alpha = 1$ \cite{Easther2002,02Danielsson} or $\alpha = 2$ \cite{Niemeyer2001,Kempf:2001fa}.
Interestingly, a covariant UV cutoff produces corrections that scale as $\sigma^{3/2}$.
While the differences in scaling may seem modest, they could make the difference between a signal being observable or not, if the Planck and Hubble scales during inflation were indeed only five to six orders of magnitude apart \cite{Shiu_2005,23Chatwin-Davies}

The covariant natural UV cutoff that we consider is a cutoff on the spectrum of the wave operator that governs the dynamics of quantized scalar fields on a curved spacetime background \cite{Kempf:1999xt,04Kempf,Kempf:2009us,10Kempf}.
The cutoff has an intrinsic interpretation as a covariant bandlimit, in the sense of Nyquist-Shannon sampling theory \cite{shannon1998mathematical,NyquistReprint}.
It restricts the density of information carried by fields in space and time in a way that is covariant.

In previous work, we implemented a covariant natural UV cutoff in single-field inflation, modeled by a single inflaton field propagating in a Friedmann-Lema{\^i}tre-Robertson-Walker (FLRW) background \cite{13Kempf,17Chatwin-Davies,23Chatwin-Davies}.
We consequently computed the form of the correction that the covariant UV cutoff $\Omega$ induces in the scalar and tensor primordial power spectra (see Eqs.~\eqref{eq:M-dS-def}, \eqref{eq:cutoff-scalar-spectrum}, and \eqref{eq:tensor-cutoff-spectrum}).
Our computation was model-agnostic, in the sense that we made no assumptions about the underlying inflationary potential.
Instead, we parametrized the inflationary FLRW background through standard slow-roll parameters, whose values are determined observationally.
The only new parameter that we introduced was thus the cutoff scale $\Omega$, which sets the effective scale of quantum gravitational physics and whose value is to be constrained by observations.

In this work, we carry out a detailed analysis of the constraints on $\Omega$ that can be obtained from current observations of the CMB.
On naturalness grounds, the cutoff $\Omega$ should not be substantially larger than the Planck mass, $M_\mrm{Pl}$, while the consistency of cosmological perturbation theory requires that $\Omega$ be larger than the inflationary Hubble scale, $H$. While the Planck scale is theoretically motivated, it remains an observational question how far below this scale the fundamental cutoff may lie. We thus aim to establish how strongly current cosmological observations can constrain $\Omega$ within the interval $(H,M_\mrm{Pl})$.

The cutoff-induced corrections to the primordial power spectra become increasingly pronounced as $\Omega$ approaches $H$, making this regime particularly promising for establishing observational lower bounds on $\Omega$. Our previous computation of Ref.~\cite{23Chatwin-Davies} is only valid when $H/\Omega$ is perturbatively small, however. To access this observationally relevant regime, we extend our previous methods to compute the corrections beyond the perturbative regime.

Ultimately, we find a surprising effective robustness of the primordial power spectra to the covariant natural UV cutoff.
This robustness extends all the way to the regime in which $\Omega \sim H$, in which the large effect of the cutoff can be absorbed in other inflationary parameters.
The source of this robustness in large part traces back to our model-agnostic parametrization of the inflationary expansion history, which then exposes alternative methods of breaking this apparent redundancy.
For example, adopting a specific inflationary model greatly increases the constraining power of current observations.
Conversely, insisting on consistency among a candidate model of inflation, the covariant UV cutoff, and observations may even inform us about preferred models of inflation themselves.

The rest of this paper is organized as follows:
We begin with a review in Sec.~\ref{sec:review} of the covariant natural UV cutoff construction, followed by a review of how to compute the cutoff-induced correction to primordial power spectra.
We also briefly present our previous perturbative result and outline the approximations that were made in arriving at it.
Sec.~\ref{sec:exact} extends the cutoff-induced correction computation beyond the $\Omega \gg H$ regime, which we then use in Sec.~\ref{sec:degeneracy} to examine in detail the constraints that may be placed on $\Omega$ based on present and near-future observational sensitivity.
We end with a discussion in Sec.~\ref{sec:discussion}, and additional technical details are presented in the appendices.

\section{Formalism}
\label{sec:review}

We begin with a review of covariant natural ultraviolet cutoffs \cite{Kempf:1999xt,04Kempf,Kempf:2009us,10Kempf} and a summary of the corrections, computed in Refs.~\cite{22Chatwin-Davies_Letter,23Chatwin-Davies}, that these cutoffs induce in primordial inflationary power spectra.
Along the way, we will highlight approximations within this computation---in particular, an ``adiabatic'' approximation for the slow-roll power spectra (Eq.~\eqref{eq:adiabatic-approx}) and approximations that were made on the basis of the corrections being small (Eq.~\eqref{eq:linearized-prev}).
We will show how to remove this latter assumption in Sec.~\ref{sec:exact}, which will prove necessary for the analysis in Sec.~\ref{sec:degeneracy}.

\subsection{Covariantly bandlimited fields}

Any effective theory of quantum fields coupled to gravity must come with a \emph{natural} ultraviolet cutoff, or in other words, a finite, minimal length scale below which the notion of fields propagating on smooth spacetime breaks down.\footnote{For examples of cutoff-free models, see, e.g.,
Refs.~\cite{Calcagni:2016ofu,Calcagni:2017via,
Modesto:2022asj,Calcagni:2022tuz}.}
How can such a finite minimal length be made covariant, so that observers with different reference frames agree on the ultraviolet cutoff?
The approach we follow here is to model covariant natural ultraviolet cutoffs via cutoffs on the spectra of the self-adjoint wave operators for fields propagating on a spacetime manifold $(M,g)$.

Why do spectral cutoffs define covariant ultraviolet cutoffs?
As an illustration, consider the simple (Euclidean) example of $M = \mathbb{R}$ on which we define the self-adjoint, one-dimensional scalar Laplacian $\triangle \equiv -d^2/dx^2$ acting on twice-differentiable functions in $L^2(\mathbb{R})$.
The continuum-orthonormalized eigenfunctions of $\triangle$ are the plane waves $e^{ikx}/\sqrt{2\pi}$, with $k \in \mathbb{R}$, and the corresponding eigenvalues are $\lambda(k) = k^2$.
The spectrum of $\triangle$ is thus the non-negative half real line, $\lambda \in [0,\infty)$, and each eigenvalue is twice degenerate, since $\lambda(k) = \lambda(-k)$.
A sharp spectral cutoff $\Omega$ is a truncation of the spectrum to the interval $[0,\Omega^2]$, which fixes a maximum $|k| = \Omega$.
The wavenumber $|k|$ of course defines a wavelength, and so a spectral cutoff indeed defines a smallest length scale $\ell_\Omega = 1/\Omega$ in this example.

Two observations are in order.
First, the Laplacian naturally generalizes to curved Euclidean manifolds, and further to Lorentzian spacetime manifolds as the scalar d'Alembertian, $\Box$.
For a smooth Lorentzian manifold with metric $g_{\mu\nu}$, the d'Alembertian reads
\begin{equation}
    \Box = \frac{1}{\sqrt{-g}}\partial_\mu \left(\sqrt{-g} g^{\mu\nu} \partial_\nu\right),
\end{equation}
and it gives rise to a self-adjoint operator once boundary conditions are specified, if necessary.
As a matter of principle at least, we may therefore define an ultraviolet cutoff via a cutoff on the spectrum of $\Box$.
Second, such a cutoff is manifestly covariant: the spectrum of $\Box$ is a list of numbers that does not depend on the particular coordinatization of $M$, and so all observers will agree on the value of $\Omega$.

A Lorentzian spectral cutoff $\Omega$ continues to define a minimal length scale, but in a sense which \emph{sampling theory} makes intuitive.
Returning to the example of $M = \mathbb{R}$, let $s(x)$ be a function whose Fourier transform, $S(k)$, vanishes outside of the compact interval $[-\Omega,\Omega]$.
Then, the Shannon-Nyquist sampling theorem and its generalizations \cite{shannon1998mathematical,NyquistReprint,LandauSampling,PesensonSampling} state that $s(x)$ may be reconstructed perfectly knowing only the set of values $\{s(x_i)\}$ that $s$ takes on any sufficiently regular discrete set of points $\{x_i\}_{i \in \mathbb{Z}}$ whose average density is at least $\Omega/\pi$.
Such a function $s$ is thus simultaneously continuous and discrete, in the sense that its continuous representation, $\{s(x)\}_{x \in \mathbb{R}}$, and its discrete representation, $\{s(x_i)\}_{i \in \mathbb{Z}}$, are informationally equivalent.
In this context, $\Omega$ is called a \emph{bandlimit}, and reconstructible functions like $s$ are called \emph{bandlimited} functions.
$\Omega$ sets the rate at which $s$ must be sampled, and as such is a cutoff on the density of information contained in bandlimited functions over their domain.

For a generic Lorentzian manifold $(M,g)$, the space of covariantly bandlimited scalar fields is, analogously,
\begin{equation}
    B_M(\Omega) = \mathrm{span}\{ f_\lambda \, | \, \Box f_\lambda = \lambda f_\lambda, |\lambda| \leq \Omega^2  \} .
\end{equation}
The cutoff is made on $|\lambda|$, since $\Box$ can have positive and negative eigenvalues.
Here as well, one can interpret $\Omega$ as a cutoff on information density in space and time.
In a nutshell, heuristic intuition is as follows:
Given a split of $M$ into time $t$ and space $\bm{x}$, $\Omega$ sets the spacetime density of sample points from which a covariantly bandlimited field $\phi(t,\bm{x}) \in B_M(\Omega)$ could be reconstructed everywhere in $M$.
Boosting to a new frame changes the split between space and time, such that sample points contract in space and dilate in time in a covariant way.
In particular, any feature at a given scale in space in one frame can be made arbitrarily small by boosting to another frame; the tradeoff is that the feature's bandwidth in time correspondingly becomes arbitrarily small.
For example, the partial Fourier transform of a field, $\phi(t,\bm{k})$, at a fixed scale $\bm{k}$ can be boosted to arbitrarily small wavelengths, but doing so dilates the set of sample points in time needed to reconstruct $\phi(t,\bm{k})$ to vanishing density, effectively freezing out the mode $\phi(t,\bm{k})$.
The smaller a feature in space, the smaller its density of degrees of freedom in time.

Thus far we have only discussed cutoffs for scalar fields; however, one could equally well derive spectral cutoffs from other types of fields, such as spinors, gauge fields, or even $(0,2)$ tensor fields.
Armed with the latter, one may aim to develop a sampling theory of curvature itself \cite{10Kempf,Reitz:2023ezz}.
Nevertheless, given the present application to inflationary cosmology, we will restrict our attention to only (real) scalar fields.

Having defined the notion of covariantly bandlimited (classical) fields, how does one actually enact the cutoff in a quantum theory of fields?
Conceptually, we implement the cutoff at the level of the field theoretic path integral.
To illustrate, consider the path integral representation of a scalar field's Feynman propagator,
\begin{equation} \label{eq:GF_PI}
    i G_F(x,x') = \frac{\int \mathcal{D}\phi \, \phi(x) \phi(x') e^{iS[\phi]}}{\int \mathcal{D}\phi \, e^{iS[\phi]}} \, .
\end{equation}
To implement a covariant bandlimit is then to restrict the integration to the space of covariantly bandlimited fields,
\begin{equation} \label{eq:GF_PI_cutoff}
    i G_F^\Omega(x,x') \coloneqq \frac{\int_{B_M(\Omega)} \mathcal{D}\phi \, \phi(x) \phi(x') e^{iS[\phi]}}{\int_{B_M(\Omega)} \mathcal{D}\phi \, e^{iS[\phi]}} \, .
\end{equation}
For free fields,\footnote{More generally, for any field whose action is of the form $S[\phi] = \int \dee x ~ \phi F(\Box) \phi$.} this prescription is equivalent to conjugating $G_F$ with projectors
\begin{equation}
P_\Omega=
\sum_{\lambda\in{\rm spec}\,\Box}
\Theta(\Omega^2-|\lambda|)
\ket{f_\lambda}\bra{f_\lambda},
\label{eq:GF-projector}
\end{equation}
where $\Theta$ denotes the Heaviside step function, and the sum includes the continuous part of the spectrum in the usual generalized sense.
Here we adopt a sharp spectral cutoff for definiteness. More generally, the step function may be replaced by a smooth cutoff function; see \cite[App.~D]{23Chatwin-Davies} for a detailed discussion.
It then follows that \cite[App.~A]{23Chatwin-Davies}
\begin{equation} \label{eq:GF-corrected}
    G_F^\Omega = P_\Omega G_F P_\Omega \, . 
\end{equation}
We will use this latter prescription for the computations that follow.

\subsection{Covariantly bandlimited fields in de Sitter}
\label{ssec:fields_in_dS}

As a practical illustration, here we review how to compute $G_F^\Omega$ for a real scalar field in de Sitter (see \cite[App.~B]{23Chatwin-Davies} for the detailed calculation).
We work with a spatially flat FLRW slicing of de Sitter
\begin{equation}\label{eq:FLRW-metric}
    \dee s^2 = a^2(\eta) \left(- \dee \eta^2 + \dee \bm{x}^2 \right) \, ,
\end{equation}
expressed in terms of conformal time $\eta \in (-\infty, 0)$, for which
\begin{equation}
    a(\eta) = \frac{1}{-H\eta} \, ,
\end{equation}
where $H > 0$ is the constant Hubble parameter.

First, due to the spatial flatness of the FLRW metric \eqref{eq:FLRW-metric}, we note that we can impose the covariant spectral cutoff Fourier mode by Fourier mode.
If $\Box f_\lambda(\eta,\bm{x}) = \lambda f_\lambda(\eta,\bm{x})$, then $\Box_{\bm{k}} f_\lambda(\eta,\bm{k}) = \lambda f_\lambda(\eta,\bm{k})$ as well, where $f_\lambda(\eta,\bm{k})$ is the Fourier transform of $f_\lambda(\eta,\bm{x})$ with respect to $\bm{x}$, and where, after the Fourier transform,
\begin{equation}\label{eq:boxk}
    \Box_{\bm{k}} = -\frac{1}{a^4} \frac{\partial}{\partial \eta}\left( a^2 \frac{\partial}{\partial \eta}  \right) - \frac{k^2}{a^2} \, ,
\end{equation}
with $k \equiv |\bm{k}|$.
The Fourier transform therefore preserves the spectrum of $\Box$, and so we may impose the cutoff on individual spatial modes $\phi(\eta,\bm{k})$ separately by restricting them to the span of eigenfunctions from $\mathrm{spec}\,\Box_{\bm{k}} \cap [-\Omega^2,\Omega^2]$.

The task at hand is therefore to solve the eigenvalue problem $\Box_{\bm{k}} f_\lambda = \lambda f_\lambda$ for the spectrum and eigenfunctions of each $\Box_{\bm{k}}$.
One complication is that $\Box_{\bm{k}}$ does not define a unique self-adjoint operator on $L^2((-\infty,0), a^4(\eta)\dee\eta)$, instead admitting a one-parameter family of self-adjoint realizations of the differential expression \eqref{eq:boxk}.
This family of self-adjoint extensions corresponds, in the canonical quantization picture, to a choice of vacuum state for the quantized field $\hat{\phi}$, and so we single out the preferred self-adjoint operator $\hat \Box_{\bm{k}}$ that results from choosing the Bunch-Davies vacuum.
Concretely, we do this by first computing $G_F(\eta,\eta';\bm{k})$ from the Fourier-transformed time ordered expectation value
\begin{equation}\label{eq:GF_canonical}
    G_F(\eta,\eta';\bm{k}) = \mrm{F.T.} \, \bra{0} T \hat{\phi}(\eta,\bm{x}) \hat{\phi}(\eta',\bm{x}') \ket{0} \, .
\end{equation}
$G_F(\eta,\eta',\bm{k})$ then splits into Hermitian and anti-Hermitian parts,
\begin{align}
\label{eq:GF-hermitian}
G_F^{\rm h}(\eta,\eta';k) &\equiv \frac{1}{2} \left[G_F(\eta,\eta';k) + G_F^*(\eta',\eta;k) \right]\,, \\
G_F^{\rm ah}(\eta,\eta';k) &\equiv \frac{1}{2} \left[G_F(\eta,\eta';k) - G_F^*(\eta',\eta;k) \right]\, ,
\label{eq:GF-antihermitian}
\end{align}
and we finally determine the spectrum of $\hat{\Box}_{\bm{k}}$ by selecting, from the formal set of solutions of $\Box_{\bm{k}}f_\lambda = \lambda f_\lambda$, those $\lambda \neq 0$ and $f_\lambda$ such that
\begin{equation} \label{eq:point_spec_cond}
    (G_F^{\mrm{h}} - \lambda^{-1})f_\lambda \in \ker \Box_{\bm k} \, .
\end{equation}
In other words, we exploit the fact that $\hat{\Box}_{\bm{k}}$ and $G_F^{\mrm{h}}$ are diagonal in the same basis, with the latter acting as a right inverse of $\hat{\Box}_{\bm{k}}$; see \cite[App.~B]{23Chatwin-Davies} for a complete discussion and Sec.~\ref{sec:exact} for a handful of further details.

\begin{figure*}[t]
  \centering
  \includegraphics[width=0.8\textwidth]{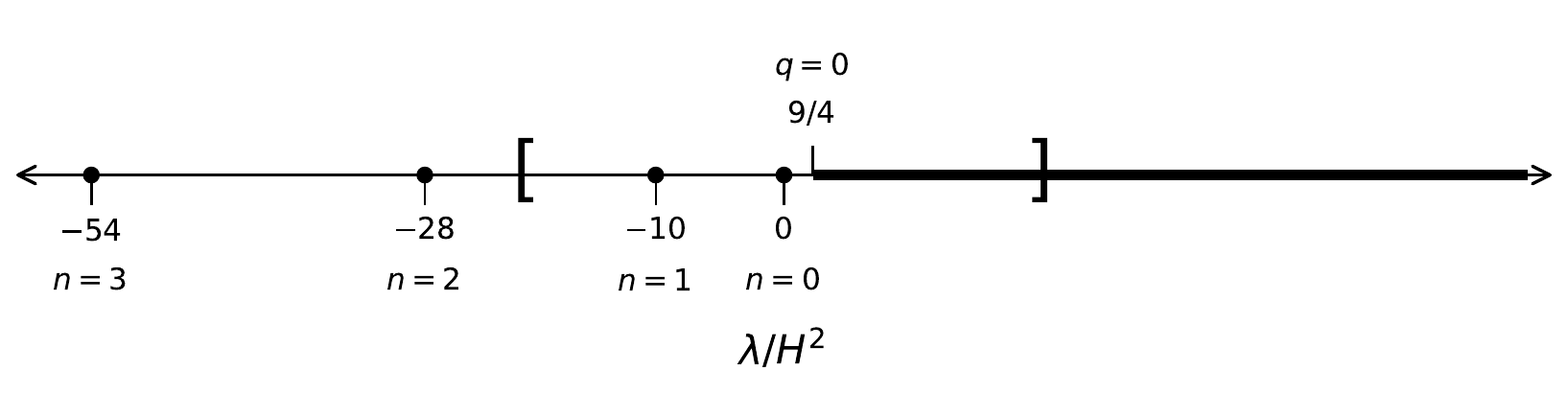}
  \caption{Eigenvalues of the de Sitter d'Alembertian under the self-adjoint extension associated with the Bunch-Davies vacuum. The spectrum is presented in units of $H^2$ and summarizes Eqs.~\eqref{eq:lambda-q} and \eqref{eq:lambda-n}. Black points denote the discrete modes labeled by $n$, while the solid black line denotes the continuous spectrum, beginning at $\lambda/H^2=9/4$ corresponding to $q=0$. The brackets illustrate the spectral range retained by an example covariant cutoff. Once $\Omega^2/H^2 < 9/4$, only the zero eigenvalue remains in the allowed subspace.}
  \label{fig:dS-spectrum}
\end{figure*}

Following this procedure, we ultimately find that $\hat{\Box}_{\bm{k}}$ has continuous spectrum labeled by $q \geq 0$, with eigenvalues
\begin{align}
\lambda(q)=H^2\left(\frac{9}{4}+q^2\right)\,,
\label{eq:lambda-q}
\end{align}
and eigenfunctions
\begin{align}
\varphi_q(\eta)=&
H^2(-\eta)^{3/2}
\sqrt{\tfrac{1}{2}q\tanh(\pi q)}
\,T_q(-k\eta)\,,
\label{eq:phiq}
\end{align}
where we define
\begin{align}
T_q(x) \coloneqq
\sech\left(\frac{\pi q}{2}\right)
\Re J_{iq}(x)-
\csch\left(\frac{\pi q}{2}\right)
\Im J_{iq}(x)\,,
\label{eq:Tqx}
\end{align}
and $J$ denotes the Bessel function of the first kind.
The point spectrum is labeled by non-negative integers $n$, with eigenvalues 
\begin{align}
\lambda_n=H^2
\left(\frac{9}{4}-p_n^2\right)\,,
\label{eq:lambda-n}
\end{align}
where we define
\begin{align}
p_n=\frac{3}{2}+2n\,,
\end{align}
and eigenfunctions
\begin{align}
\psi_n(\eta)=H^2
\sqrt{2p_n}(-\eta)^{3/2}J_{p_n}(-k\eta)\,.
\label{eq:psi-n}
\end{align}
The point spectrum begins at $\lambda_0=0$,\footnote{Having fixed the nonzero eigenvalues using Eq.~\eqref{eq:point_spec_cond}, orthonormality of the resulting eigenvectors implies that $\lambda = 0$ is also in the point spectrum.} and subsequent eigenvalues are separated from this zero mode by finite gaps; the point spectrum is thus unbounded from below.
The continuous spectrum begins at $\lambda=9H^2/4$ and is unbounded from above, as illustrated in Fig.~\ref{fig:dS-spectrum}. 

At this point, computing $G_F^\Omega(\eta,\eta';\bm{k})$ is conceptually straightforward but subtle to execute in practice:
One forms the spectral projectors $P_\Omega$ in Eq.~\eqref{eq:GF-projector} (where now the sum is over the spectrum of $\Box_{\bm{k}}$) and computes $G_F^\Omega = P_\Omega G_F P_\Omega$, using the expression for $G_F$ resulting from Eq.~\eqref{eq:GF_canonical}.

\subsection{Primordial power spectra}

Next, we very briefly review the slow-roll inflationary setup in which we work and the primordial power spectra that receive corrections when the covariant cutoff is imposed.
Comprehensive references on the subject include Refs.~\cite{92Mukhanov,dodelson2003modern,weinberg2008cosmology,09Baumann_note}; see also Sec.~2 of Ref.~\cite{23Chatwin-Davies} for a short review using the same notation and conventions as here.

We consider single-field slow-roll inflation and work consistently to leading order in the slow-roll expansion.
Writing
\begin{align}
    g_{\mu\nu}(\eta,\bm{x}) &= a^2(\eta) \eta_{\mu\nu} + h_{\mu\nu}(\eta,\bm{x}) \\
    \phi(\eta,\bm{x}) &= \bar{\phi}(\eta) + \delta\phi(\eta,\bm{x}),
\end{align}
the spatially homogeneous background inflaton field $\bar\phi(\eta)$ gives rise to a FLRW spacetime, having the metric \eqref{eq:FLRW-metric} and a slowly-varying Hubble parameter
\begin{equation} \label{eq:Hubble}
    H(\eta) = \frac{a'(\eta)}{a^2(\eta)} .
\end{equation}
Meanwhile, the inflaton's and the metric's inhomogeneous, linearized perturbations are quantized.
At leading order, the only gauge-invariant degrees of freedom are the scalar Mukhanov-Sasaki variable, $\mathcal{R}(x)$, and a transverse, traceless tensor $h_{ij}(x)$ (i.e., gravitational wave perturbations).
Up to a tensor numerator, each independent polarization of $h_{ij}(x)$ has the dynamics of a scalar field on the FLRW background with scale factor $a(\eta)$.
The Mukhanov-Sasaki variable $\mathcal{R}(x)$ is itself a scalar field of course, but it sees a modified scale factor $z = a \bar{\phi}'/a'$.

The scalar and tensor primordial power spectra, respectively, are defined as
\begin{align}
    \Delta_\mathcal{R}^2(k) &\coloneqq \frac{k^3}{2\pi^2 z(\eta_k)^2}|u_{\bm k}(\eta_k)|^2 \, ,\\
    \Delta_\mathcal{T}^2(k) &\coloneqq \frac{k^3}{2\pi^2a(\eta_k)^2}\frac{64\pi}{M_\mrm{Pl}^2}|v_{\bm k}(\eta_k)|^2 \, ,
\end{align}
where $u_{\bm{k}}$ and $v_{\bm k}$ are the mode functions of $\mathcal{R}$ and $h_{ij}$.
They are evaluated at the horizon crossing time for the mode $k$, which is defined through the relation
\begin{equation}
k=a(\eta_k)H(\eta_k)\,.
\label{eq:horizon-crossing}
\end{equation}
In the Bunch-Davies vacuum state, the primordial power spectra then read
\begin{align}
    \label{eq:R-theory}
    \Delta_\mathcal{R}^2(k) &= \left. \frac{H^2}{\pi \epsilon M_\mrm{Pl}^2} \right|_{\eta = \eta_k} \, ,\\
    \Delta_\mathcal{T}^2(k) &= \left. \frac{16H^2}{\pi M_\mrm{Pl}^2} \right|_{\eta = \eta_k} \, ,
\end{align}
where $M_\mrm{Pl}$ denotes the Planck mass and where we have introduced the first slow-roll parameter
\begin{align} 
\epsilon =-\frac{\dee\ln H}{\dee\ln a}\,. 
\label{eq:epsilon} 
\end{align}

For comparing with data, the standard parametrizations for the scalar and tensor primordial spectra are
\begin{align}
\Delta_{\mathcal R}^2(k) &=A_{\rm s}\left(\frac{k}{k_*}\right)^{n_{\rm s}-1}\label{eq:PPS-parameterization-scalar}, \\
\Delta_\mathcal{T}^2(k)&=A_t\left(\frac{k}{k_*}\right)^{n_t}.
\label{eq:PPS-parameterization-tensor}
\end{align}
Here and throughout this article, we set the pivot scale to $k_*=0.05\,{\rm Mpc}^{-1}$.
The tensor-to-scalar ratio is defined as the ratio of the tensor and scalar amplitudes,
\begin{align}
r\equiv\frac{A_t}{A_{\rm s}}\,,
\label{eq:r-def}
\end{align}
while $n_s$ and $n_t$ are the scalar and tensor spectral tilts.

The primordial scalar power spectrum is well constrained through its imprints on the CMB and large-scale structure.
The \textit{Planck} satellite measured the scalar spectral tilt and amplitude to be $n_{\rm s}=0.9649\pm0.0042$ and $10^{9}A_{\rm s}=2.100\pm0.030$, respectively, at $68\%$ confidence \cite{Planck2018VI}, with further improvements possibly obtained by combining \textit{Planck} with other ground-based CMB measurements \cite{26SPT}.
In contrast, no primordial tensor signal has yet been detected.
Current observations therefore provide only upper bounds on the tensor power spectrum, with the tightest constraint on the tensor-to-scalar ratio being $r<0.036$ at $95\%$ confidence from the BICEP/Keck Collaboration \cite{21BK18}.

\subsection{Slow-roll inflationary predictions}\label{sec:slow-roll}

Finally, we ask how the primordial power spectra are modified when we introduce the covariant natural ultraviolet cutoff $\Omega$.
To this end, note that the power spectra can be written in terms of (the spatial Fourier transform of) the gauge-invariant perturbations' Feynman propagators, evaluated at equal times:\footnote{$G_{\mathcal{R}}(\eta_k,k)$ is obtained from Eq.~\eqref{eq:GF_canonical} by taking the field $\phi$ to be $\mathcal{R}$ and evaluating the modulus of its Feynman propagator, $|G_F|$, at $\eta = \eta' = \eta_k$. $G_{\mathcal{T}}(\eta_k,k)$ is computed similarly, modulo a tensor numerator; see, e.g., \cite[Sec.~2]{23Chatwin-Davies}. The additional factor of 2 in $\Delta^2_\mathcal{T}$ accounts for the two independent polarizations of $h_{ij}$.}
\begin{align}
    \Delta_\mathcal{R}^2(k) &= 4\pi k^3 G_{\mathcal{R}}(\eta_k, k) \\
    \Delta_\mathcal{T}^2(k) &= 8\pi k^3 G_{\mathcal{T}}(\eta_k, k)
\end{align}
Therefore, once an inflationary expansion history has been specified via $a(\eta)$, or equivalently $H(\eta)$,\footnote{The modified scale factor $z(\eta)$ satisfies $z'/z^2 = H(1+\epsilon+\delta)$, where $\epsilon$ and $\delta$ are the first two slow-roll parameters. Therefore, $H(\eta)$ and this auxiliary ``$z$ Hubble parameter'' agree up to terms that are linear in the slow-roll parameters and which drop out of the final leading-order result \cite[Sec.~2]{23Chatwin-Davies}.} we can directly apply the spectral machinery of Sec.~\ref{ssec:fields_in_dS} to compute the corrected power spectra using the covariantly bandlimited propagators \eqref{eq:GF-corrected}.
For the remainder of this section, we will focus on the scalar primordial power spectrum, but the computations for $\Delta_\mathcal{T}^2$ are analogous.

Three comments are in order.
First, instead of computing the bandlimited power spectrum $\Delta_{\mathcal{R},\Omega}^2(k)$ directly, it is convenient to compute the relative change in the power spectrum,
\begin{equation}
\frac{\delta\Delta_{\mathcal R}^2}
{\Delta_{\mathcal R}^2}
\equiv\frac{
\Delta_{\mathcal R,\Omega}^2
-
\Delta_{\mathcal R}^2
}{
\Delta_{\mathcal R}^2
}
=
\frac{
\left|G_F^\Omega\right|
-
\left|G_F\right|
}{
\left|G_F\right|
}\,.
\label{eq:delta-PPS-exact}
\end{equation}
Let $P_\Omega^\perp = 1 - P_\Omega$ denote the complementary orthogonal projector, whence
\begin{align}
\delta G_F&\equiv
G_F^\Omega-G_F\nonumber\\
&=P_\Omega^\perp G_F P_\Omega^\perp
-P_\Omega^\perp G_F
-G_F P_\Omega^\perp ,
\label{eq:dGF-def}
\end{align}
and where the shifts in the Hermitian and anti-Hermitian parts of the propagator, $\delta G_F^{\rm h}$ and $\delta G_F^{\rm ah}$, are defined analogously.
When evaluated at equal times, $G_F$ and $\delta G_F^{\rm ah}$ are purely imaginary, while $
\delta G_F^{\rm h}$ is purely real.
It then follows that
\begin{align}
\frac{\delta\Delta_{\mathcal R}^2}
{\Delta_{\mathcal R}^2}
=
\sqrt{
\left(
1+\frac{\delta G_F^{\rm ah}}{G_F}
\right)^2
+
\left(
\frac{i\,\delta G_F^{\rm h}}{G_F}
\right)^2
}
-1\,.
\label{eq:exact-full}
\end{align}

Second, if we assume that $|\delta G_F| \ll |G_F|$, then $\delta \Delta_\mathcal{R}^2/\Delta_\mathcal{R}^2$ admits a significant simplification.
Expanding Eq.~\eqref{eq:exact-full} to first order, we find that
\begin{align}
\frac{\delta\Delta_{\mathcal R}^2}
{\Delta_{\mathcal R}^2}
&=
\frac{\delta G_F^{\rm ah}}
{G_F}
+
\mathcal O(\delta G_F^2) \, ;
\label{eq:linearized-prev}
\end{align}
in other words, the correction to the power spectrum only depends on the anti-Hermitian part of the propagator.

Third, solving the spectral problem to compute $\delta G_F$ is intractable for general $a(\eta)$.
Even for simple inflationary expansion histories such as power law inflation, we do not have closed-form expressions for the spectrum and eigenfunctions of the self-adjoint $\hat{\Box}_{\bm{k}}$.
To overcome this difficulty, we make an ``adiabatic'' approximation in which we explicitly solve for $\delta G_F$ on a de Sitter background, and then let $H$ in the resulting solution vary slowly, effectively implementing a de Sitter cutoff mode-by-mode.
Let us explain how this works.

For the case of de Sitter, with $a(\eta) = (-H\eta)^{-1}$, the horizon crossing condition \eqref{eq:horizon-crossing} boils down to $-k\eta_k = 1$.
The correction $\delta \Delta_\mathcal{R}^2/\Delta_\mathcal{R}^2$ is then independent of $k$, as it should be in de Sitter, since the size of the Hubble horizon seen by each mode $k$ at horizon crossing is the same when $H$ is constant.
The correction only depends on the ratio $\sigma = H/\Omega$ of the Hubble scale to the cutoff.
After a handful of approximations, in Ref.~\cite{23Chatwin-Davies} we ultimately found that
\begin{align}
\mathcal M_{\rm dS}(\sigma)
\coloneqq
\left.
\frac{\delta\Delta_{\mathcal R}^2}
{\Delta_{\mathcal R}^2}
\right|_{\rm dS} \approx \mathcal{C} \frac{\sigma^{3/2}}{\ln(\sigma/2)}\sin\left( \frac{1}{\sigma} \ln\frac{e\sigma}{2}  \right)\, ,
\label{eq:M-dS-def}
\end{align}
where $\mathcal{C} = (2/\pi)(\cos 1 + \sin 1) \approx 0.880$.

Given a slowly-varying $H(\eta)$, in order to restore $k$-dependence, we let $H(k)$ denote the Hubble parameter seen by mode $k$ when it crosses the horizon, and we make the approximation
\begin{equation} \label{eq:adiabatic-approx}
    \frac{\delta \Delta_\mathcal{R}^2}{\Delta_\mathcal{R}^2} \approx \mathcal{M}_{\mrm{dS}}(\sigma(k)) \,
\end{equation}
where
\begin{equation}
    \sigma(k) = \frac{H(k)}{\Omega} \equiv \frac{H(\eta_k)}{\Omega} \, .
\end{equation}
To parametrize the $k$-dependence of $H(k)$, we use the horizon-crossing condition in Eq.~\eqref{eq:horizon-crossing} together with the definition of the first slow-roll parameter in Eq.~\eqref{eq:epsilon} to obtain
\begin{align}
\frac{\dee\ln H}{\dee\ln k}
=
-\frac{\epsilon}{1-\epsilon}
=
-\epsilon
+
\mathcal O(\epsilon^2)\,.
\label{eq:dlnH-dlnk}
\end{align}
At leading order in slow roll, $\epsilon$ may therefore be evaluated at the pivot scale, yielding
\begin{align}
H(k)
=
H_*
\left(
\frac{k}{k_*}
\right)^{-\epsilon_*}\, ,
\label{eq:H-k}
\end{align}
where a subscript * denotes evaluation at the pivot scale $k_*$.
Moreover, at this order,
\begin{align}
r &= 16\epsilon_*\label{eq:consistency-r}\,,
\\
n_t &= -2\epsilon_* = -\frac{r}{8}\,,
\label{eq:consistency-nt}
\end{align}
and
\begin{equation}
    H_* = M_{\rm Pl} \sqrt{\pi A_{\rm s}\epsilon_*} \, .
\end{equation}
Putting it all together, we obtain
\begin{align}
\sigma(k)
=
\frac{M_{\rm Pl}}{4\Omega}
\sqrt{\pi A_{\rm s} r}
\left(
\frac{k}{k_*}
\right)^{-r/16}\,.
\label{eq:sigma-r}
\end{align}
Therefore, for fixed $A_{\rm s}$ and cutoff scale $\Omega$, the tensor-to-scalar ratio controls both the normalization of $\sigma(k)$ and its weak scale dependence across Fourier modes.
Throughout this work, we restrict to this leading adiabatic prescription.

\section{Exact Correction in de Sitter}
\label{sec:exact}

The final, approximate form of the correction $\mathcal{M}_{\rm dS}(\sigma)$ given in Eq.~\eqref{eq:M-dS-def} was obtained in Ref.~\cite{23Chatwin-Davies} under the assumption that $|\delta G_F|$ is small compared to $|G_F|$.
For comparing with observations, however, it will be necessary to access the regime in which $\sigma = H/\Omega \sim 1$, which results in $O(1)$ corrections to $\Delta_\mathcal{R}^2$.
Therefore, here we recompute $\mathcal{M}_{\rm dS}(\sigma)$ starting from Eq.~\eqref{eq:exact-full} and without making any perturbative approximations.

In exact de Sitter, the Feynman propagator in the Bunch-Davies vacuum reads
\begin{align}
&G_F(\eta,\eta';k)=-\frac{i\pi H^2}{4}
(-\eta)^{3/2}(-\eta')^{3/2}\nonumber\\
&\qquad\times\bigg[
\Theta(\eta-\eta')
H_{3/2}^{(1)}(-k\eta)
H_{3/2}^{(2)}(-k\eta')
\nonumber\\
&\qquad+\Theta(\eta'-\eta)
H_{3/2}^{(2)}(-k\eta)
H_{3/2}^{(1)}(-k\eta')
\bigg]\,,
\label{eq:GF-BD}
\end{align}
where $H_{\nu}^{(1)}$ and $H_{\nu}^{(2)}$ are Hankel functions of the
first and second kind, respectively.
It is convenient to define the non-normalizable zero-mode
\begin{align}
\chi_0(\eta)=
\sqrt{3}\,
H^2
(-\eta)^{3/2}
J_{-3/2}(-k\eta)\, ,
\label{eq:chi0}
\end{align}
which is a second linearly independent solution to the differential equation $\Box_{\bm{k}}f=0$ in addition to the normalizable eigenvector $\psi_0(\eta)$ defined in Eq.~\eqref{eq:psi-n}.
It then follows that the anti-Hermitian and Hermitian parts of the propagator read
\begin{align}
G_F^{\rm ah}(\eta,\eta';k)
&=-\frac{i\pi}{12H^2}
\Big[\psi_0(\eta)\psi_0(\eta')\nonumber\\
&\qquad+
\chi_0(\eta)\chi_0(\eta')
\Big]
\label{eq:GFah-zero-modes}
\end{align}
and
\begin{align}
G_F^{\rm h}(\eta,\eta';k)
={}&
\frac{\pi}{12H^2}
\left[
\Theta(\eta-\eta')
-
\Theta(\eta'-\eta)
\right]
\nonumber\\
&\times
\left[
\chi_0(\eta)\psi_0(\eta')
-
\psi_0(\eta)\chi_0(\eta')
\right]\,.
\label{eq:GFh-zero-modes}
\end{align}

The shifts $\delta G_F^{\rm ah}$ and $\delta G_F^{\rm h}$ (see Eq.~\eqref{eq:dGF-def}) are generated by the complementary projector $P_\Omega^\perp$, whose integral kernel is explicitly given by
\begin{equation}
\begin{aligned}
P_\Omega^\perp(\eta,\eta')=
\int_Q^\infty
&\dee q\,
\varphi_q(\eta)\varphi_q(\eta')\\
&+
\sum_{n\geq N}
\psi_n(\eta)\psi_n(\eta')\,.
\end{aligned}
\label{eq:Pperp-spectral}
\end{equation}
(There are no complex conjugations because the $\varphi_q$ and $\psi_n$ are real-valued.)
In terms of $\sigma$, the lower limit for the excluded continuous spectrum is then
\begin{align}
Q(\sigma)
=
\begin{cases}
\sqrt{\sigma^{-2}-\dfrac{9}{4}},
& \sigma<\dfrac{2}{3}\,;
\\[6pt]
0,
& \sigma\geq\dfrac{2}{3}\,,
\end{cases}
\label{eq:Qdef}
\end{align}
while the corresponding discrete threshold is
\begin{align}
N=\min
\left\{
n:
p_n>
\sqrt{
\sigma^{-2}+\frac{9}{4}
}
\right\}\,.
\label{eq:Ndef}
\end{align}
The action of $P_\Omega^\perp$ on $f \in L^2((-\infty,0), a^4(\eta)\dee\eta)$ is then computed via
\begin{equation}
    (P_\Omega^\perp f)(\eta) = \int_{-\infty}^0 P_\Omega^\perp(\eta,\eta')f(\eta')\,a^4(\eta')\,\dee\eta' \, .
\end{equation}

We evaluate the anti-Hermitian and Hermitian corrections separately
below.

\subsection{Anti-Hermitian correction}
\label{sec:exact-ah}

Starting from Eq.~\eqref{eq:GFah-zero-modes}, note that $\psi_0$, being the $\lambda~=~0$ eigenvector, does not belong to the excluded spectral subspace, so that $P_\Omega^\perp \psi_0 = 0$.
Consequently, all terms involving the projection of $\psi_0$ vanish, and the anti-Hermitian cutoff correction is determined entirely by the projection of the second zero-mode solution $\chi_0$.
Evaluating $\delta G_F^{\rm ah}$ at equal times then gives
\begin{align}
\delta G_F^{\rm ah}(\eta,\eta;k)
={}&
\frac{i\pi}{6H^2}
\left(P_\Omega^\perp\chi_0\right)(\eta)
\nonumber\\
&\times
\left[
\chi_0(\eta)
-
\frac{1}{2}
\left(P_\Omega^\perp\chi_0\right)(\eta)
\right]\,,
\label{eq:dGFah}
\end{align}
where
\begin{align}
\left(P_\Omega^\perp\chi_0\right)(\eta)
={}&
\int_Q^\infty
\dee q\,
\langle\varphi_q,\chi_0\rangle
\varphi_q(\eta)
\nonumber\\
&+
\sum_{n\geq N}
\langle\psi_n,\chi_0\rangle
\psi_n(\eta)\,.
\label{eq:Pchi}
\end{align}
Unlike $\psi_0$, $\chi_0$ is not a normalizable function in $L^2((-\infty,0),a^4(\eta)\,\dee\eta)$, so its projection onto the spectral modes requires some care.
We use $\langle f, \chi_0\rangle$ to denote the formal inner-product-like pairing
\begin{equation} \label{eq:formal-pairing}
    \langle f, \chi_0\rangle \coloneqq \int_{-\infty}^0 f^*(\eta) \chi_0(\eta) \, a^4(\eta) \, \dee\eta \, ,
\end{equation}
which reduces to the ordinary $L^2((-\infty,0),a^4(\eta)\,\dee\eta)$ overlap integral whenever that integral converges.

The discrete and continuous contributions in Eq.~\eqref{eq:Pchi} behave somewhat differently.
For the discrete modes $n\geq N\geq1$ excluded by the cutoff, the overlap integral is convergent and gives
\begin{align}
\langle\psi_n,\chi_0\rangle
=
-\frac{
\sqrt{6p_n}(-1)^n
}{
\pi n(3+2n)
}\,.
\label{eq:disc-pairing}
\end{align}
At fixed $k$ and $\eta$, the terms being summed in Eq.~\eqref{eq:Pchi} decrease rapidly in magnitude and alternate in sign as $n$ increases, so the sum converges rapidly and is straightforward to evaluate numerically.

For the continuum modes, by contrast, the corresponding overlap integral does not converge in the conventional sense. Its generalized value can be defined by analytic continuation (equivalently, by the Hadamard finite part), yielding
\begin{align}
\langle\varphi_q,\chi_0\rangle
=
-\frac{
2\sqrt{3q\tanh(\pi q)}
}{
\pi\left(\frac{9}{4}+q^2\right)
}\,.
\label{eq:cont-pairing}
\end{align}
The definition of this generalized pairing is discussed in detail in App.~\ref{app:hadamard}.

Using Eqs.~\eqref{eq:phiq} and \eqref{eq:cont-pairing}, the continuous contribution to Eq.~\eqref{eq:Pchi} reads
\begin{align}
\left(P_\Omega^\perp\chi_0\right)_{\rm cont}
=
-\sqrt{3}\,
H^2
\left(
-\frac{2\eta}{\pi}
\right)^{3/2}
I(Q;-k\eta)\,,
\label{eq:Pchi-cont}
\end{align}
where we have defined
\begin{align}
I(Q;x)
\equiv
\int_Q^\infty
\dee q\,
\mathcal{I}(q;x)\,,
\label{eq:Iexact}
\end{align}
with the integrand
\begin{align}
\mathcal{I}(q;x)
\equiv
\frac{\sqrt{\pi}}{2}
\frac{
q\tanh(\pi q)
}{
\frac{9}{4}+q^2
}
T_q(x)\,.
\label{eq:I-integrand}
\end{align}
As was shown in Ref.~\cite{23Chatwin-Davies}, the integral $I(Q;x)$ admits the leading large-$Q$ expansion
\begin{align}
I_{\rm asy}(Q;x)\coloneqq
\frac{
\sin\left[
Q-Q\ln(2Q/x)
\right]
}{
Q^{3/2}\ln(2Q/x)
}\,.
\label{eq:Iasym-tail-main}
\end{align}
Since $Q \approx \sigma^{-1}$ when $\sigma \ll 1$, this asymptotic form was the cornerstone of the smallness approximation made in Ref.~\cite{23Chatwin-Davies} and ultimately yields the rightmost side of Eq.~\eqref{eq:M-dS-def}.

To go beyond this approximation, in principle we need only evaluate Eq.~\eqref{eq:Iexact} numerically.
The difficulty in doing so, however, lies in its large-$q$ tail.
The function $T_q(x)$ in Eq.~\eqref{eq:Tqx} is composed of Bessel functions of imaginary order, whose direct numerical evaluation becomes increasingly delicate at large $q$.
At the same time, the resulting integrand oscillates with progressively shorter wavelength as a function of $q$.
Although the integral is convergent, extending direct quadrature far into this regime therefore requires both the stable evaluation of large-imaginary-order Bessel functions and the resolution of increasingly rapid oscillations.
We instead treat the large-$q$ tail using its analytic asymptotic form.

\begin{figure}[t]
  \centering
  \includegraphics[width=0.9\columnwidth]{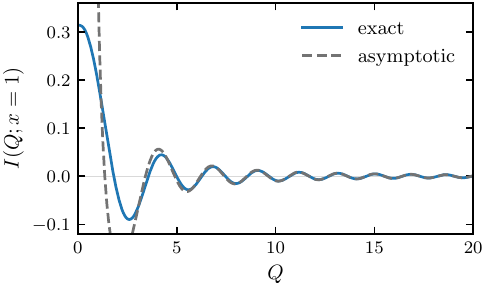}
  \caption{The continuum integral $I(Q;x)$ evaluated at horizon crossing $x=1$ of Eq.~\eqref{eq:Iexact}, which enters the cut-off projection of the second zero solution, $P_{\Omega}^{\perp}\chi_0$, in Eq.~\eqref{eq:Pchi}. We compare the exact evaluation using the hybrid integral of Eq.~\eqref{eq:Ihybrid} with the large-$Q$ asymptotic form of Eq.~\eqref{eq:Iasym-tail-main}. The asymptotic approximation breaks down noticeably for $Q\lesssim 5$, demonstrating the need for the hybrid evaluation as the cutoff approaches the Hubble scale.}
  \label{fig:IQ}
\end{figure}

Concretely, we define a transition scale $C$ such that, whenever $Q<C$, we split the continuum integral $I(Q;x)$ as
\begin{align}
I(Q;x)
\approx
\int_Q^C
\dee q\,
\mathcal{I}(q;x)
+
I_{\mrm{asy}}(C;x) \, .
\label{eq:Ihybrid}
\end{align}
The first term is then evaluated numerically using the exact integrand over the finite interval $Q\leq q\leq C$.
We find that the final numerical result is relatively insensitive to the precise choice of the transition scale when $C\gtrsim30$; for illustration, see Fig.~\ref{fig:IQ}.
Conservatively, we choose $C = 60$.
Whenever $Q \geq C$, we approximate $I(Q;x)$ with $I_\mathrm{asy}(Q;x)$.

\begin{figure}[t]
  \centering
\includegraphics[width=\columnwidth]{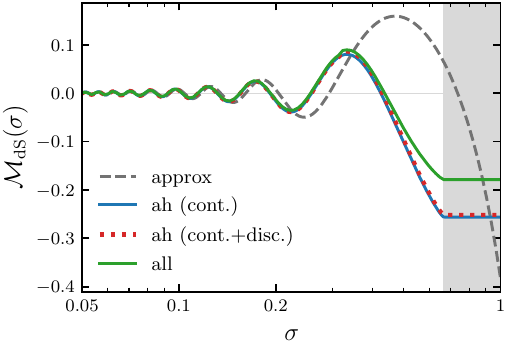}
  \caption{Fractional correction $\mathcal M_{\rm dS}(\sigma)\equiv \delta\Delta_{\mathcal R}^2/\Delta_{\mathcal R}^2$ to the primordial power spectrum in de Sitter space, shown as a function of the cutoff ratio $\sigma=H/\Omega$ at successive levels of approximation. The grey dashed curve [approx] shows the asymptotic perturbative result of Eq.~\eqref{eq:M-dS-def} obtained in previous work. The blue curve [ah (cont.)] improves on this result by evaluating the continuum contribution to the anti-Hermitian correction in Eq.~\eqref{eq:dGFah} exactly, while the red curve [ah (cont.+disc.)] additionally includes the discrete contribution. The green curve [all] further incorporates the Hermitian correction in Eq.~\eqref{eq:dGFh}. As $\sigma$ increases, the exact anti-Hermitian and Hermitian contributions become increasingly important, leading to significant deviations from the previous approximate result. The grey shaded region indicates the saturation regime, $\sigma>2/3$, where the fractional correction remains unchanged as the cutoff approaches the Hubble scale.}
  \label{fig:fraction-ds-sigma}
\end{figure}

We have now provided a controlled evaluation of $P_\Omega^\perp\chi_0$ over the full cutoff ratio $\sigma$, without assuming $\sigma$ to be small.
Substituting Eq.~\eqref{eq:Pchi} into Eq.~\eqref{eq:dGFah} then gives the cutoff correction to the anti-Hermitian propagator, from which the fractional correction to the primordial power spectrum is obtained through Eq.~\eqref{eq:exact-full}.
In Fig.~\ref{fig:fraction-ds-sigma}, we compare the result based on the asymptotic approximation of Eq.~\eqref{eq:Iasym-tail-main} (i.e., the result used in our previous work \cite{23Chatwin-Davies}) with the exact anti-Hermitian correction obtained from the hybrid evaluation of the continuum contribution together with the discrete spectrum.
The two results begin to deviate appreciably at $\sigma\gtrsim0.15$, where the fractional correction itself reaches the percent level, demonstrating the necessity of our hybrid treatment of $I(Q;x)$.
Across the full range of $\sigma$, the anti-Hermitian correction remains dominated by the continuum contribution, while the discrete contribution remains small.

\subsection{Hermitian correction}
\label{sec:exact-h}

We now turn to the correction from the Hermitian part of the propagator, $\delta G_F^{\rm h}$, which was completely ignored in Ref.~\cite{23Chatwin-Davies} under the assumption that it is perturbatively small when $\sigma\ll 1$.

Directly inserting Eq.~\eqref{eq:GFh-zero-modes} into the analogous expression to Eq.~\eqref{eq:dGF-def} for $\delta G_F^{\rm h}$ leads to a complicated set of nested, highly oscillatory multidimensional integrals that are difficult to organize into a controlled analytic or numerical evaluation.
A substantial simplification is obtained by expanding $G_F^{\rm h}$ in the $\psi_n$ and $\varphi_q$ basis.

We deduce this expansion as follows.
Let $f_\lambda$ denote either a continuous or discrete eigenfunction (Eqs.~\eqref{eq:phiq} and \eqref{eq:psi-n}) with nonzero eigenvalue $\lambda$.
The Hermitian propagator acts as the inverse of the d'Alembertian on the nonzero spectral subspace, up to a possible contribution from the zero-mode sector. Its explicit action, obtained using Eq.~\eqref{eq:GFh-zero-modes}, is
\begin{align}
(G_F^{\rm h}f_\lambda)(\eta)
=
\frac{1}{\lambda}
f_\lambda(\eta)
-
\frac{\pi}{12H^2}
\langle f_\lambda, \chi_0\rangle
\psi_0(\eta)\,,
\label{eq:GFh-action}
\end{align}
where the first term is the expected inverse-eigenvalue contribution, while the second lies entirely along the normalizable zero mode $\psi_0$.
The spectral pairings for the discrete and continuous modes are given in Eqs.~\eqref{eq:disc-pairing} and \eqref{eq:cont-pairing}, respectively.
A detailed derivation of Eq.~\eqref{eq:GFh-action}, including the explicit recovery of the inverse-eigenvalue term and the accompanying zero-mode contribution, is given in App.~\ref{app:GFh-action}.
Then, recalling that $G_F^\mathrm{h}$ must be Hermitian, the spectral representation of its integral kernel must be
\begin{align}
&G_F^{\rm h}(\eta,\eta';k)=
\sum_{n=1}^{\infty}
\frac{1}{
\lambda_n
}\psi_n(\eta)\psi_n(\eta')
\nonumber\\
&\qquad+
\int_0^\infty
\dee q\,
\frac{1}{
\lambda(q)
}\varphi_q(\eta)\varphi_q(\eta')
\nonumber\\
&\qquad-
\frac{\pi}{12H^2}
\left[
\chi_0(\eta)\psi_0(\eta')
+
\psi_0(\eta)\chi_0(\eta')
\right].
\label{eq:GFh-spectral}
\end{align}

Since $P_\Omega^\perp$ is orthogonal to the zero eigenvector $\psi_0$, using Eq.~\eqref{eq:GFh-spectral} to compute $\delta G_F^{\rm h}$ and evaluating at equal times yields
\begin{align}
\delta G_F^{\rm h}(\eta,\eta;k)
=&
-
\sum_{n\geq N}
\frac{1}{
\lambda_n
}\psi_n(\eta)^2\nonumber\\
&-
\int_Q^\infty
\dee q\,
\frac{1
}{
\lambda(q)
}\varphi_q(\eta)^2
\nonumber\\
&+
\frac{\pi}{6H^2}
\psi_0(\eta)
(P_\Omega^\perp\chi_0)(\eta).
\label{eq:dGFh}
\end{align}
The Hermitian correction is therefore reduced to a rapidly convergent discrete sum, a continuum integral, and the same projected non-normalizable mode $P_\Omega^\perp\chi_0$ defined in Eq.~\eqref{eq:Pchi} for the anti-Hermitian correction. The continuum integral in the second line of Eq.~\eqref{eq:dGFh} has a similar slowly decaying large-$q$ tail to $I(Q;x)$ in Eq.~\eqref{eq:Iexact}, and is evaluated with the same hybrid strategy as Eq.~\eqref{eq:Ihybrid}, treating the low-$q$ region numerically and the high-$q$ tail asymptotically.

We show the impact of including the Hermitian propagator correction on the fractional cutoff correction in de Sitter space in Fig.~\ref{fig:fraction-ds-sigma}. For $\sigma\ll1$, the Hermitian contribution remains negligible, justifying its omission in previous work. It becomes noticeable for $\sigma\gtrsim0.3$ and reaches the $\sim10\%$ level for $\sigma\gtrsim0.5$. In this regime, its positive contribution to the fractional correction in Eq.~\eqref{eq:exact-full} partially compensates the suppression from the anti-Hermitian term, thereby reducing the absolute magnitude of the total correction induced by the covariant cutoff.

\subsection{Spectral saturation}
\label{sec:saturation}

With the Hermitian and anti-Hermitian contributions assembled above, we can now evaluate the relative shift in the scalar primordial power spectrum in de Sitter space, $\mathcal M_{\rm dS}(\sigma)$, even as $\sigma \rightarrow 1$, or in other words, $\Omega \rightarrow H$. The full correction is shown by the green curve in Fig.~\ref{fig:fraction-ds-sigma}. 

A striking feature is that the correction saturates before this limit is reached.
$\mathcal M_{\rm dS}$ becomes independent of the cutoff ratio for $\sigma\ge2/3$, corresponding to $\Omega\le3H/2$.
Lowering $\Omega$ further, including through $\Omega=H$ and (in principle) below the Hubble scale, imparts no further modification to the primordial power spectra.
At first sight, this may appear counterintuitive: as the cutoff approaches the Hubble scale, one might expect increasingly drastic modifications, rather than the correction becoming completely saturated.

However, the origin of this saturation is transparent from the de Sitter spectrum shown in Fig.~\ref{fig:dS-spectrum}. For the Bunch-Davies self-adjoint realization of $\Box_{\bm{k}}$ considered here, the continuous spectrum begins at $\lambda=9H^2/4$, while all nonzero discrete eigenvalues satisfy $|\lambda_n|>9H^2/4$. The only eigenvector below this threshold is the isolated normalizable zero eigenvector, $\lambda_0=0$. It follows that once $\Omega\le3H/2$, all nonzero spectral components have been projected out and the cutoff projector reduces exactly to $P_0 = \ket{\psi_0}\bra{\psi_0}$.
Because the sharp cutoff retains the zero mode for any positive $\Omega$, the projector remains unchanged as $\Omega$ is lowered further.

Numerically, the saturated correction is
\begin{align}
\mathcal M_{\rm sat}\simeq -0.179.
\label{eq:M-sat-value}
\end{align}
This is also the largest magnitude attained by the full de Sitter correction, so that $|\mathcal M_{\rm dS}(\sigma)|$ is bounded by $|\mathcal M_{\rm sat}|$ over the full range of the sharp covariant cutoff.

\section{Observational Constraining Power}
\label{sec:degeneracy}

We now extend the exact de Sitter correction to slow-roll inflation using the adiabatic extension reviewed in Sec.~\ref{sec:slow-roll}. This adiabatic extension is adopted throughout the results and discussion in this section. Evaluating the de Sitter result at horizon crossing, $x=-k\eta=1$, gives the fractional correction $\mathcal M_{\rm dS}(\sigma)$, which depends only on the cutoff ratio. Under the extension, slow roll introduces a Fourier-scale dependence through $\sigma(k)=H(k)/\Omega$, reflecting the slow evolution of $H$. From Eq.~\eqref{eq:sigma-r},
$d\ln\sigma/d\ln k=-r/16$, so the induced scale dependence is very weak. Across the broad range
$k\in[10^{-4},1]\,{\rm Mpc}^{-1}$, covering the Fourier scales relevant to CMB observations \cite{18PlanckI}, the current $95\%$ upper bound $r<0.036$ \cite{21BK18} implies that $\sigma$ varies by less than about $2\%$ across the Fourier scales.

\begin{figure*}
  \centering
\includegraphics[width=0.8\textwidth]{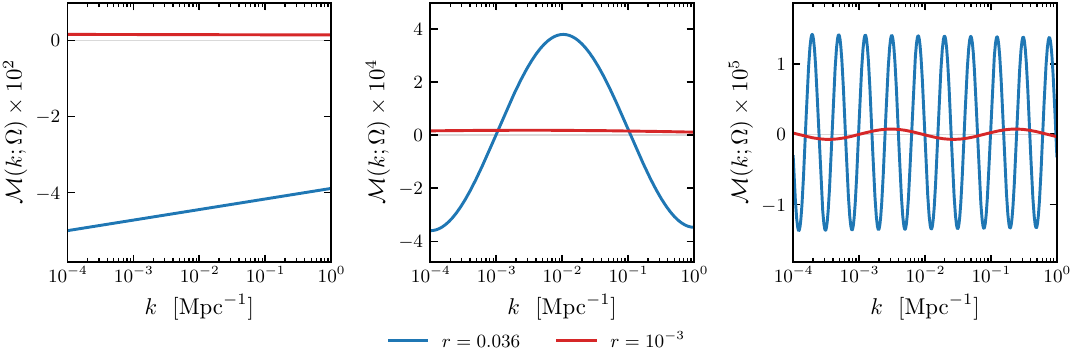}
  \caption{Fractional cutoff correction $\mathcal M(k;\Omega)$ across $k\in[10^{-4},1]\,{\rm Mpc}^{-1}$ for different combinations of cutoff scale $\Omega$ and tensor-to-scalar ratio $r$ values. From left to right, the three panels have the cutoff scale set as $\Omega/M_{\rm Pl}=8.2\times10^{-6}$,
  $2.4\times10^{-4}$, and $1.7\times10^{-3}$, respectively. The blue and red curves are for $r=0.036$ and $10^{-3}$. Note that the scale of the vertical axes is different in each panel to show the signals' shapes. The correction increases in amplitudes as the cutoff scale moves away from the Planck scale.}
  \label{fig:examples}
\end{figure*}

Following Eqs.~\eqref{eq:PPS-parameterization-scalar} and \eqref{eq:adiabatic-approx}, the cutoff-modified scalar primordial power spectrum is
\begin{align}
\Delta_{\mathcal R,\Omega}^2(k)
=
A_{\rm s}
\left(\frac{k}{k_*}\right)^{n_{\rm s}-1}
\left[
1+\mathcal M(k;\Omega)
\right]\,,
\label{eq:cutoff-scalar-spectrum}
\end{align}
where $\mathcal M(k;\Omega)\equiv 
\mathcal M_{\rm dS}\!\left[\sigma(k)\right]$. We show the representative fractional corrections $\mathcal{M}(k;\Omega)$ for single-field slow-roll inflation in Fig.~\ref{fig:examples}, fixing $A_{\rm s} = 2.1\times 10^{-9}$ and $n_{\rm s}=0.965$ at best-fit Planck values. When $\Omega$ values become small and close to Hubble scales, the corrections reach percent level in amplitudes but there remain fewer oscillations. Increasing the cutoff scale closer to Planck scales produces more rapid oscillatory features, but at the cost of a rapid decrease of the amplitude of the correction. Smaller $r$ values further decrease the number of oscillations at fixed cutoff scales. 

The representative signals in Fig.~\ref{fig:examples} therefore suggest a tradeoff between the amplitude of the correction and the amount of oscillatory structure it contains. We now quantify these two features across the $r$--$\Omega$ parameter space using two simple diagnostics.

To characterize the correction amplitude, we define
\begin{align}
\mathcal A(\Omega,r)
\equiv
\max_k
\left|
\mathcal M(k;\Omega,r)
\right|.
\label{eq:amplitude-def}
\end{align}
To quantify the amount of oscillatory structure, we define an approximate oscillation count from the phase of the small-$\sigma$ asymptotic correction in Eq.~\eqref{eq:M-dS-def}, derived in previous work:
\begin{equation}
\Phi(k)\equiv
\frac{\ln[e\sigma(k)/2]}{\sigma(k)}.
\end{equation}
The number of oscillations across a logarithmic interval $\Delta\ln k$ is then estimated as
\begin{equation}
N_{\rm osc}\simeq \frac{|\Delta\Phi|}{2\pi}.
\end{equation}
Using the slow-roll evolution of $\sigma(k)$ from Eq.~\eqref{eq:sigma-r} gives
\begin{align}
N_{\rm osc}
\simeq
\frac{r\,\Delta\ln k}{32\pi}
\frac{\ln(2/\sigma_*)}{\sigma_*},
\qquad
\sigma_*\equiv\frac{H_*}{\Omega}\,.
\label{eq:Nosc}
\end{align}
Here $N_{\rm osc}$ is used only as an approximate diagnostic of the oscillatory structure over the chosen $k$ interval and does not enter the calculation of the correction itself.

\begin{figure*}
  \centering
  \includegraphics[width=0.8\textwidth]{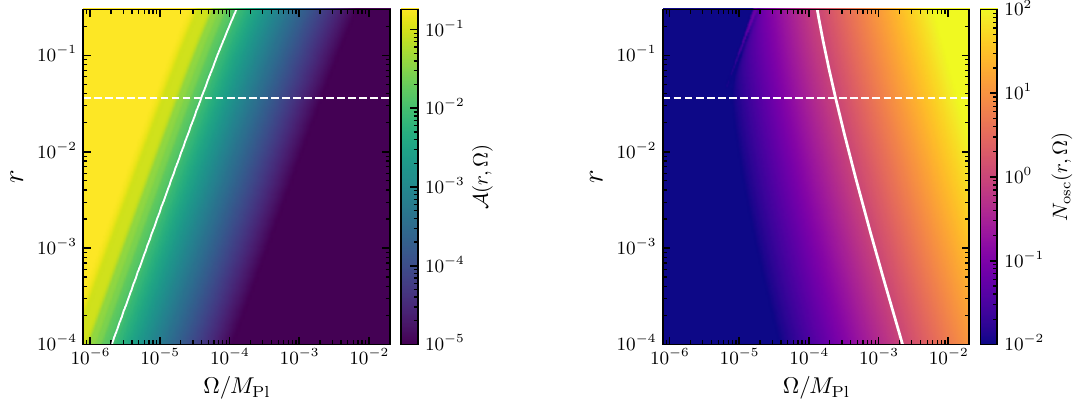}
  \caption{Amplitude and scale dependence of the cutoff correction over $k\in[10^{-4},1]\,{\rm Mpc}^{-1}$. The left subplot shows the correction amplitude  $\mathcal A(r,\Omega)=\max_k|\mathcal M(k;\Omega)|$, with the percent-level correction $\mathcal A=10^{-2}$ contour shown in the solid white line. The right subplot illustrates the approximate number of oscillations $N_{\rm osc}(r,\Omega)$ across the same window as defined in Eq.~\eqref{eq:Nosc}, with $N_{\rm osc}=1$ shown in the solid white line. The dashed lines mark the current $95\%$ upper bound $r=0.036$. Increasing $\Omega$ produces more oscillations but rapidly decreases their amplitude, leaving little overlap between an appreciable correction and resolved scale dependence for observationally allowed $r$.}
  \label{fig:amp-nosc}
\end{figure*}

The values of these two diagnostics across the $r$--$\Omega$ plane are shown in Fig.~\ref{fig:amp-nosc}. The trends seen in Fig.~\ref{fig:examples} are now manifest quantitatively: the correction amplitude grows rapidly toward lower $\Omega$, whereas the number of oscillations increases toward larger $\Omega$. Below the current tensor-to-scalar ratio bound, $r<0.036$, there is little overlap between the region where the correction reaches the percent level, $\mathcal A>0.01$, and the region containing more than one oscillation, $N_{\rm osc}>1$.

This limited overlap in Fig.~\ref{fig:amp-nosc} highlights the difficulty of constraining the covariant cutoff signal. A correction with appreciable amplitude but little scale dependence can resemble a smooth change in the primordial amplitude or tilt, whereas a rapidly oscillating correction is more distinctive but becomes increasingly suppressed in amplitude. The exact de Sitter result derived in Sec.~\ref{sec:saturation} demonstrates the limiting case of this behavior: once $\sigma\ge2/3$, the correction reaches the constant saturated value $\mathcal M_{\rm sat}$ at around $-17.9\%$ but loses all scale dependence.

The preceding comparison holds $A_{\rm s}$ and $n_{\rm s}$ fixed and therefore characterizes only the intrinsic shape of the cutoff correction. In an actual cosmological inference, however, the primordial power spectrum must be constrained jointly with the cutoff scale. Variations in $A_{\rm s}$ and $n_{\rm s}$ can absorb sufficiently smooth cutoff-induced changes, so the degeneracy suggested by Fig.~\ref{fig:amp-nosc} becomes central to the observability of the signal and the resulting constraints on $\Omega$. We therefore now turn to this degeneracy explicitly.

We compare the fiducial no-cutoff spectrum of Eq.~\eqref{eq:PPS-parameterization-scalar} with some $A_{\rm s}$ and $n_{\rm s}$ values to a cutoff model with shifted primordial parameters $A_{\rm s}'$ and $n_{\rm s}'$
\begin{align}
\Delta_{\mathcal R,\Omega}^2(k)
=
A_{\rm s}'
\left(\frac{k}{k_*}\right)^{n_{\rm s}'-1}
\left[
1+
\mathcal M_{\rm dS}\!\left(\sigma'(k)\right)
\right],
\label{eq:compensated-spectrum}
\end{align}
where the shifted cutoff ratio $\sigma'(k)$ is obtained from Eq.~\eqref{eq:sigma-r} with $A_{\rm s}\rightarrow A_{\rm s}'$. Importantly, varying $A_{\rm s}'$ does more than rescale the primordial power spectrum itself: through the characteristic inflationary Hubble scale $H_*$, it also changes the cutoff ratio entering $\mathcal M_{\rm dS}$ and the fractional cutoff correction. By contrast, $n_{\rm s}'$ does not enter $\sigma'(k)$ in the leading-order slow roll.

We characterize the difference between the shifted cutoff and fiducial spectra through
the fractional residual
\begin{align}
 R(k;\Omega,r,A_{\rm s}',n_{\rm s}')
\equiv
\frac{
\Delta_{\mathcal R,\Omega}^2(k;A_{\rm s}',n_{\rm s}')
}{
\Delta_{\mathcal R}^2(k;A_{\rm s},n_{\rm s})
}
-1.
\label{eq:residual-def}
\end{align}
For $A_{\rm s}'=A_{\rm s}$ and $n_{\rm s}'=n_{\rm s}$, without shifting the primordial parameters,
this residual reduces to the cutoff correction itself, $R(k;\Omega,r,A_{\rm s},n_{\rm s})=\mathcal M(k;\Omega,r)$. We then allow $A_{\rm s}'$ and $n_{\rm s}'$ to shift away from their fiducial $A_{\rm s}$ and $n_{\rm s}$ values and examine how much these shifts can reduce the residual cutoff signal. To characterize the mismatch between the two spectra over the full
$k$ range, we define
\begin{align}
 R_{\max}(\Omega,r;A_{\rm s}',n_{\rm s}')
\equiv
\max_k
\left| R(k;\Omega,r,A_{\rm s}',n_{\rm s}')
\right|.
\label{eq:residual-max}
\end{align}

\begin{figure}
  \centering
  \includegraphics[width=\columnwidth]{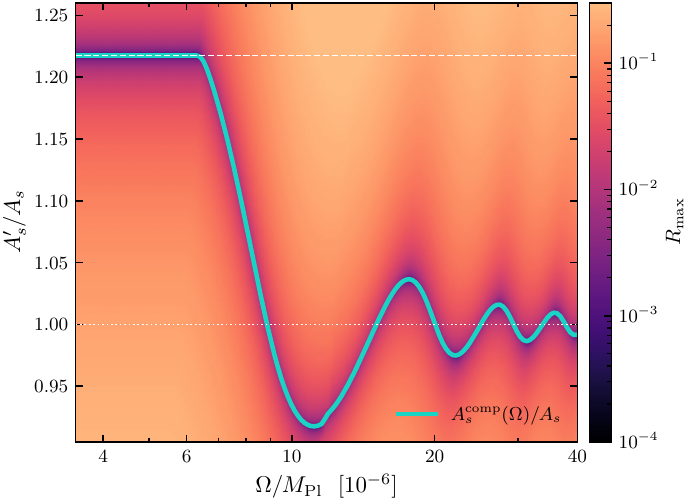}
  \caption{Nonlinear $A_{\rm s}$-$\Omega$ degeneracy at $r=0.036$ with $n_{\rm s}=0.965$ fixed. The color scale shows the maximum fractional residual $ R_{\max}(\Omega;A_{\rm s}')$ defined in Eq.~\eqref{eq:residual-max} between the fiducial spectrum with amplitude $A_{\rm s}=2.1\times 10^{-9}$ and the cutoff spectrum with shifted amplitude $A_{\rm s}'$, as $A_{\rm s}'$ and $\Omega$ are varied. The cyan curve shows the best-compensating amplitude $A_{\rm s}^{\rm comp}(\Omega)/A_{\rm s}$, while the white horizontal lines mark the fiducial value $A_{\rm s}'/A_{\rm s}=1$ and the saturated compensation $1/(1+\mathcal M_{\rm sat})\simeq1.22$ when cutoff scales approach the Hubble scale.}
  \label{fig:valley}
\end{figure}

We first probe the degeneracy between the cutoff scale and the primordial amplitude by varying only $A_{\rm s}'$, which isolates the dominant degeneracy between the cutoff correction and primordial power spectrum. Figure~\ref{fig:valley} shows $ R_{\max}$ across the $(A_{\rm s}',\Omega)$ plane at $r=0.036$. The most prominent feature in the figure is a narrow compensation valley, which defines an approximate relation $A_{\rm s}^{\rm comp}(\Omega)$: for each cutoff scale $\Omega$, an appropriate
shift in $A_{\rm s}'$ nearly cancels the cutoff correction across the full $k$ range, leaving the resulting spectrum close to the fiducial no-cutoff spectrum. 

The structure of this compensation valley is nontrivial because $A_{\rm s}'$ affects both the overall primordial amplitude and the cutoff correction itself, so varying $A_{\rm s}'$ also changes the correction being compensated. The resulting degeneracy is therefore neither linear nor monotonic. Instead, the compensation relation $A_{\rm s}^{\rm comp}(\Omega)$ traces the behavior of the de Sitter cutoff function $\mathcal M_{\rm dS}(\sigma)$ shown in Fig.~\ref{fig:fraction-ds-sigma}. In the saturated large-correction regime, the valley approaches
$A_{\rm s}^{\rm comp}/A_{\rm s}\simeq1.22$, while toward larger $\Omega$ it oscillates around the fiducial value $A_{\rm s}^{\rm comp}=A_{\rm s}$ as the cutoff correction is progressively suppressed. Fig.~\ref{fig:valley} illustrates the challenge for a joint Bayesian inference of $\Omega$ and $A_{\rm s}$: over much of the parameter space, changes in the cutoff scale can be almost entirely compensated by shifts in the primordial amplitude, producing a narrow and strongly nontrivial degeneracy ridge.

Having illustrated the structure of the $A_{\rm s}$--$\Omega$ degeneracy, we now quantify how much of the cutoff signal remains after this compensation. For each combination of $(r,\Omega)$, we minimize the maximum residual over the shifted primordial amplitude
\begin{align}
\min_{A_{\rm s}'}\, R_{\max}(\Omega,r;A_{\rm s}'),
\label{eq}
\end{align}
which corresponds to following the $A_{\rm s}$--$\Omega$ compensation valley identified above. We then repeat the minimization allowing both $A_{\rm s}'$ and $n_{\rm s}'$ to vary, so that changes in the primordial tilt can additionally absorb the remaining smooth scale dependence.

\begin{figure*}
  \centering
\includegraphics[width=0.8\textwidth]{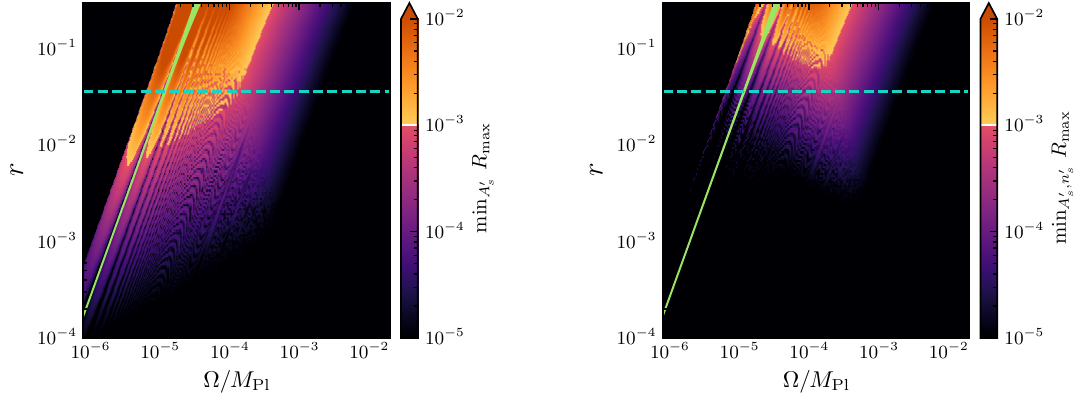}
  \caption{Residual cutoff signal after compensation with different primordial parameters over the $(\Omega,r)$ plane. The left panel shows $\min_{A_{\rm s}'}\, R_{\max}(\Omega,r;A_{\rm s}',n_{\rm s})$ with $n_{\rm s}'=n_{\rm s}$, minimizing the maximum residual across the full $k$ range by varying the primordial amplitude alone. The right panel shows $\min_{A_{\rm s}',n_{\rm s}'}\, R_{\max}(\Omega,r;A_{\rm s}',n_{\rm s}')$ after jointly varying the amplitude and tilt. The diagonal ridges follow lines $\Omega\propto r^{1/2}$, along which $\sigma(k_*)$ of Eq.~\eqref{eq:sigma-r} is fixed, and trace the phase of the cutoff oscillations relative to the $k$ window. The color scale switches from purple to orange at the $10^{-3}$ benchmark and saturates at $10^{-2}$. The narrow green band marks where the first nonzero discrete eigenmode ($n=1$) crosses the sharp cutoff in Eq.~\eqref{eq:Ndef} at $\sigma=1/\sqrt{10}$. The resulting discontinuity in $\mathcal{M}_{\rm dS}(\sigma(k))$ cannot be absorbed by $A_{\rm s}'$ or $n_{\rm s}'$, leaving an uncompensated residual of $\min R_{\max}\simeq2.6\times10^{-3}$. Higher discrete modes produce steps below $3\times10^{-5}$ and are not visible. The cyan dashed line indicates the current upper bound $r=0.036$. Varying $A_{\rm s}'$ alone removes most of the cutoff signal, while varying $n_{\rm s}'$ further absorbs the remaining smooth scale dependence, reducing the residual below $10^{-3}$ for $r<0.036$ except within the narrow green band.}
  \label{fig:residuals}
\end{figure*}

The resulting minimized residuals are shown in Fig.~\ref{fig:residuals}. We take a fractional residual of $10^{-3}$ as a useful benchmark for observability, since measuring signals below this level becomes increasingly challenging in view of the numerical accuracy of cosmological Boltzmann codes, instrumental systematics and astrophysical foregrounds, and cosmic variance. Compensation by $A_{\rm s}'$ alone already reduces the cutoff signal below this level over most of the currently allowed range of the tensor-to-scalar ratio, leaving a region at approximately $0.006 \lesssim r \lesssim 0.036$ and small $\Omega$ where the residual reaches a few $\times10^{-3}$. Once both $A_{\rm s}'$ and $n_{\rm s}'$ are allowed to vary, this remaining region disappears: the residual falls below $10^{-3}$ throughout the observationally relevant parameter space. For cutoff corrections with smooth scale dependence, such as that shown in the left panel of Fig.~\ref{fig:examples}, much of this dependence can be absorbed by a shift in the primordial tilt. Thus, although the uncompensated cutoff correction can reach the percent level or larger, very little of this signal remains distinguishable once the standard primordial amplitude and tilt are allowed to vary jointly with $\Omega$.

The freedom in $A_{\rm s}$ and $n_{\rm s}$ due to their degeneracy with the cutoff scale $\Omega$ has a direct interpretation in terms of the inflationary potential. Introduce the potential slow-roll quantities
\begin{align}
\epsilon_V
&\equiv
\frac{M_{\rm Pl}^2}{16\pi}
\left(
\frac{V_{,\phi}}{V}
\right)^2,
&
\eta_V
&\equiv
\frac{M_{\rm Pl}^2}{8\pi}
\frac{V_{,\phi\phi}}{V},
\label{eq:potential-slowroll}
\end{align}
which characterize the local slope and curvature of the inflationary potential, respectively. At leading slow-roll order, the primordial parameters obey
\begin{align}
r&\simeq 16\epsilon_V \simeq 16\epsilon\,,\nonumber\\
n_{\rm s}-1&\simeq
-6\epsilon_V+2\eta_V\,,\nonumber\\
A_{\rm s}&\simeq
\frac{8}{3}
\frac{V_*}{M_{\rm Pl}^4\epsilon_V}\,.
\label{eq:potential-observables}
\end{align}

Thus, at fixed $r$, $\epsilon_V$ fixes the local slope of the potential, $A_{\rm s}$ fixes its height at the pivot, and $n_{\rm s}$ fixes the local curvature through $\eta_V$. The $A_{\rm s}$--$\Omega$ compensation found in Fig.~\ref{fig:valley} therefore has a direct inflationary interpretation. When $A_{\rm s}$ is varied, the compensation relation $A_{\rm s}^{\rm comp}(\Omega)$ corresponds to an $\Omega$-dependent rescaling of the potential normalization
\begin{align}
V_\Omega(\phi)
\simeq
\frac{A_{\rm s}^{\rm comp}(\Omega)}{A_{\rm s}}V(\phi)\,.
\end{align}
In this sense, the compensation valley defines a family of differently normalized inflationary potentials, associated with different cutoff scales, that produce nearly the same primordial power spectrum that will satisfy cosmological observations. Allowing $n_{\rm s}$ to vary extends this interpretation beyond a pure normalization change. The local shape of the potential can then vary with $\Omega$ as well, so the compensated models form a broader family of inflationary potentials whose normalization and local curvature jointly vary with the cutoff scale.

If the inflationary potential is specified by an underlying particle-physics model, such as Higgs inflation \cite{08Bezrukov}, the freedom to vary $n_{\rm s}$ independently is substantially reduced. Nevertheless, the overall normalization of the inflationary potential need not be fixed by particle physics. In Higgs inflation, for example, the potential normalization depends on the nonminimal coupling to gravity, which is not independently determined by Standard Model measurements. The leading $A_{\rm s}$--$\Omega$ degeneracy can therefore persist even when the shape of the inflationary potential is theoretically constrained.

The discussion above has shown that the cutoff correction to the scalar power spectrum can be largely absorbed by variation in the primordial parameters. It remains to ask whether the tensor spectrum provides an independent two-point observable that could break this degeneracy. Within the leading-order adiabatic slow-roll approximation adopted here, both scalar and tensor perturbations are described by the same instantaneous de Sitter calculation, which does not resolve the difference between their effective backgrounds. Consequently, both receive the same fractional cutoff correction, determined by $\sigma(k)=H(k)/\Omega$ evaluated at horizon crossing \cite{23Chatwin-Davies}
\begin{align}
\Delta_{\mathcal{T},\Omega}^2(k)
=
A_t
\left(\frac{k}{k_*}\right)^{n_t}
\left[
1+\mathcal M(k;\Omega)
\right]\,.
\label{eq:tensor-cutoff-spectrum}
\end{align}
Hypothetically, a future  detection of the tensor power spectrum would constrain $r$ and thereby identify the relevant region of Figs.~\ref{fig:amp-nosc} and~\ref{fig:residuals}, but would not provide an independent fractional cutoff signature capable of breaking the scalar degeneracy between $A_{\rm s}$ and $\Omega$ under our assumptions.

Nevertheless, the additional compensation afforded by varying the scalar \emph{tilt} does not generally extend to the tensor spectrum, whose tilt is fixed by the leading-order consistency relation $n_t = -r/8$.
Defining the tensor residual $R_t$ analogously to Eq.~\eqref{eq:residual-def} and denoting the scalar residual by $R_s$, since $A_t = rA_s$, it follows that
\begin{equation}
    \frac{1+R_t(k)}{1+R_s(k)} = \left(\frac{k}{k_*}\right)^{n_s-n_s'} \, .
    \label{eq:scalar-tensor-redisual-fixed-k}
\end{equation}
(Note that we have suppressed the arguments $\Omega$, $r$, $A_s'$, and $n_s'$ for brevity.)
Therefore, even if $R_s(k)$ is made extremely small by varying $n_s'$, Eq.~\eqref{eq:scalar-tensor-redisual-fixed-k} enforces a weak $k$-dependence in the tensor residual at fixed $r$. A hypothetical, sufficiently precise measurement of the tensor spectral shape could therefore partially lift the degeneracy.

If the compensated model is allowed to have a floating $r'$, then exact compensation is still not possible.
In this case, Eq.~\eqref{eq:scalar-tensor-redisual-fixed-k} generalizes to
\begin{equation}
    \frac{1+R_t(k)}{1+R_s(k)} = \frac{r}{r'} \left(\frac{k}{k_*}\right)^{n_s-n_s'-(r'-r)/8} \, .
\end{equation}
Exact simultaneous compensation would require this expression to equal one everywhere.
However, unity at the pivot scale $k = k_*$ forces $r = r'$, whence we recover Eq.~\eqref{eq:scalar-tensor-redisual-fixed-k}.
While exact compensation is thus not possible, varying $r$ would certainly improve a joint fit.

The residuals identified above provide a useful measure of the distinguishable cutoff signal. Upcoming CMB experiments are expected to reach the few-$10^{-3}$ level for primordial features, compared with approximately percent-level sensitivity from Planck \cite{18PlanckI,24Ballardini,25Simon}, making $10^{-3}$ an optimistic near-term benchmark. Our compensation analysis also varies only the amplitude and tilt within the leading slow-roll treatment adopted here. Higher-order freedom in the primordial power spectrum, such as running of the spectral index, lies beyond this approximation and could absorb additional scale dependence of the correction, potentially reducing the remaining residuals further.

Taken together, these results show that even a large raw cutoff correction need not translate into a comparably large observable signature. The dominant degeneracy between the cutoff correction by $\Omega$ is with the primordial amplitude. Varying $A_{\rm s}$ generates a family of compensated inflationary spectra, or equivalently inflationary potentials with different normalizations, associated with different cutoff scales but hard to distinguish at the two-point level. Allowing $n_{\rm s}$ to vary further absorbs much of the remaining smooth scale dependence, leaving residuals at or below the $10^{-3}$ level throughout the observationally relevant parameter space. Remarkably, this remains true even as the cutoff scale approaches the Hubble scale, where the uncompensated correction itself can become large. Within the adiabatic extension and leading-order slow-roll treatment considered here, our results indicate that even such extreme cutoff scales can remain effectively indistinguishable in the primordial scalar and tensor two-point spectra.

\section{Discussion}\label{sec:discussion}

We investigated how the presence of a covariant natural ultraviolet cutoff at an energy scale $\Omega$ leads to a correction to the primordial power spectra in the form of small, scale-dependent oscillations that are superimposed on the spectra.
The natural UV cutoff $\Omega$ should be expected to be no smaller than the Hubble scale $H$ in order to maintain consistency with the standard inflationary scenario.    
It is of course also to be expected that the natural UV cutoff $\Omega$ is not significantly larger than $M_{\rm Pl}$.
Our goal here has been to investigate to what extent CMB observations are able to constrain the cutoff scale $\Omega$ within the range $(H,M_{\rm Pl})$.

We found that the part of the interval in which $\Omega$ is close to $H$ is of particular observational interest because the predicted correction to the power spectra is largest in that regime. In contrast, the cutoff-induced correction is suppressed if $\Omega$ is close to $M_{\rm Pl}$, i.e., for small $\sigma := H/\Omega$, as can be read off from 
the expression \eqref{eq:M-dS-def} which is valid for perturbatively small $\sigma$.
For the important regime of larger $\sigma$, where $\Omega$ is close to $H$, we developed in Sec.~\ref{sec:exact} a semi-analytic method to calculate the correction in the scalar primordial power spectrum, $\delta \Delta_\mathcal{R}^2/\Delta_\mathcal{R}^2$, which remains accurate as $\Omega \rightarrow H$. 
The correction to the tensor spectrum may be computed analogously; we will revisit this point shortly.
Sec.~\ref{sec:degeneracy} then presented a detailed analysis of the constraints on $\Omega$ that may be obtained from current observational data.

\subsubsection*{Effective strong robustness}

In principle, the corrections arising from a natural UV cutoff, $\Omega$, can be large: As $\Omega \rightarrow H$, the correction $\delta \Delta_\mathcal{R}^2/\Delta_\mathcal{R}^2$ remains finite and saturates at approximately $18\%$ once $\Omega\le3H/2$.
Technically, it saturates because below this scale is where the cutoff has exhausted the nonzero spectrum of the wave operator and only the isolated $\lambda=0$ eigenvector remains.

Over the interval $(H,M_{\rm Pl})$, there is a tradeoff between the amplitude of the correction and its oscillation frequency, with the frequency decreasing as the amplitude grows, i.e., as $\Omega$ approaches $H$.
When $\Omega$ is comparable to $H$ and the amplitude becomes substantial, its frequency drops and the correction is nearly scale-independent over the observable range of $k$. As a crucial consequence, the predicted correction, which is in principle large, is strongly degenerate with the primordial amplitude $A_{\rm s}$.
When only a fraction of an oscillation falls within the observable range of $k$, allowing $n_{\rm s}$ to vary further absorbs much of the remaining smooth scale dependence. Toward the other end of the interval $(H,M_{\rm Pl})$, i.e., if the natural UV cutoff scale $\Omega$ is closer to $M_{\rm Pl}$, the oscillations become sufficiently rapid to produce a distinctive scale dependence. However, their amplitude is then too small to be resolved by current or near-future observations.

The net result is, therefore, that the inflationarily predicted primordial power spectra are observationally extremely robust to the presence of a natural covariant UV cutoff $\Omega$. Neither the large but nearly scale-independent corrections at low cutoff scales nor the small oscillatory corrections at high cutoff scales leave an appreciable distinguishable signature. As a consequence, the distinguishable residual effect is reduced to the $10^{-3}$ level or below over the observationally relevant parameter space.

Curiously, this robustness for low $\Omega$ at least mathematically extends to the seemingly unphysical regime where $\Omega$ is smaller than $H$.
This is because of the phenomenon that a covariant UV cutoff does not imply a hard cutoff on spatial wavelengths (as is clear because this would be noncovariant). Instead, the covariant UV cutoff merely implies that the modes that are beyond the cutoff possess vanishingly small bandwidths \cite{13Kempf}.
As a consequence, even with a covariant UV cutoff below $H$ in place, modes still exist above the cutoff and undergo the usual inflationary freezing as they cross the Hubble scale.

Let us recall, however, that the robustness of the inflationary predictions to the presence of a covariant UV cutoff $\Omega$ near $H$ is not due to the impact of the UV cutoff on the predicted spectra being small.
Instead, the robustness is due to that impact being absorbable in other cosmological parameters that are not currently independently observable. If or when these cosmological parameters are fixed, by observation or by assumption, then this removes the robustness and the impact of a covariant UV cutoff on the power spectra could thereby become observable. 

Suppose, for example, that one was given an inflationary potential $V(\phi)$---perhaps picked out by some preferred theory of quantum gravity---including its overall scale and where inflation began on $V(\phi)$.
Then, there would be no freedom to absorb the correction induced by $\Omega$ and one could expect to significantly constrain $\Omega$ as it approaches the scale of $H$.
A milder phrasing of this point is that a principled method of determining the expansion history $\sigma(k)$ (i.e., a more constrained alternative to Eq.~\eqref{eq:sigma-r}) could break the degeneracy that we observe here.

Alternatively, if one holds the cutoff fixed, then absorbing its effect given observed data implies a specific relation among $\Omega$ and the slow-roll inflationary parameters, as illustrated by Fig.~\ref{fig:valley}.
Suppose, however, that one were to identify additional corrections---for example, Planckian sources of primordial non-Gaussianity---whose effect could also be absorbed by the same parameters, but which provide independent constraints.
Enough such independent constraints could effectively over-constrain the parameters that we allow to float, effectively saturating their capacity to absorb corrections.
This method of breaking the observed degeneracy does not rely on knowing the precise expansion history; one could even envision using such a method of over-constraint to extract information about $V(\phi)$ independently.
It is therefore of interest to comprehensively explore how the seeming robustness or degeneracy of the power spectra to the presence of a covariant natural UV cutoff can be broken.  

\subsubsection*{Degeneracy and the tensor spectrum}

An immediate question is whether a simultaneous measurement of both the scalar and tensor spectra could break the cutoff's degeneracy.
To the order at which we work, only a partial breaking is possible.
At leading order in slow-roll parameters, the scalar and tensor power spectra receive the same fractional shift, as evident from Eqs.~\eqref{eq:cutoff-scalar-spectrum} and \eqref{eq:tensor-cutoff-spectrum}.
One can simultaneously absorb an overall offset in both power spectra with the scalar spectral amplitude, but the compensation obtained by varying the scalar tilt does not carry over to the tensor spectrum. A sufficiently precise measurement of the tensor spectrum could therefore break the degeneracy in part, even within the adiabatic approximation employed here.

At higher order for slow-roll parameters, comparing the scalar and tensor corrections provides an additional pathway to breaking the degeneracy.
Recall that the scalar perturbation $\mathcal{R}$ experiences an auxiliary, effective scale factor $z(\eta)$.
This is in contrast to the tensor perturbation, which propagates in a FLRW background having the physical scale factor $a(\eta)$.
The Hubble parameter should therefore be taken to be $H[a(\eta)] = a'/a^2$ for the tensor perturbations and as $H[z(\eta)] = z'/z^2$ for the scalar perturbations.
Consequently, a scalar comoving mode and a tensor comoving mode, both at scale $k$, cross their Hubble horizons at different times.
It likewise follows that the Hubble parameter at horizon crossing, $H(k)$, is different for scalar and tensor modes.
Since the slow-roll scale dependence enters the fractional shift $\mathcal{M}[\sigma(k)]$ primarily through the slowly-evolving ratio $\sigma(k) = H(k)/\Omega$, an exact treatment of the scalar and tensor perturbations would therefore yield different $\mathcal{M}$'s and provide a different means of breaking the degeneracy.

Implementing distinct computations of $\mathcal{M}[\sigma(k)]$ for the scalar and tensor perturbations is challenging because it necessarily requires going beyond the leading-order adiabatic treatment that we gave here.
Recall that, here, we approximated the correction to the primordial power spectrum by a matched de Sitter result:
Let $H(\eta)$ be a slowly-rolling Hubble parameter, and let $H(k)$ again denote the Hubble parameter seen by the mode $k$ at horizon crossing.
We approximated $\mathcal{M}$ by the correction, $\mathcal{M}_{\rm dS}$, computed for a de Sitter universe having a constant Hubble parameter $H = H(k)$.
The error that we make with this approximation is of the same order as the error made in truncating to first order in slow-roll parameters.
Crucially, at this order, the Hubble parameters for both $a(\eta)$ and $z(\eta)$ coincide.
To consistently model the distinction between $a(\eta)$ and $z(\eta)$ therefore requires computing the exact fractional correction $\mathcal{M}[\sigma(k)]$, or at minimum going beyond leading order.

The primary technical obstruction to this approach is that the spectrum and eigenfunctions of the d'Alembertian for generic slowly-rolling FLRW are not known in closed form.
Moreover, even in exact de Sitter, evaluating the cutoff-modified propagator requires careful regularization of divergent spectral projections (see App.~\ref{app:hadamard}).
Added to the technical challenge of numerically selecting a preferred self-adjoint realization of the d'Alembertian and solving for its eigenfunctions and eigenvalues, the result is a truly formidable computational challenge.
A controlled slow-roll expansion around the de Sitter solution may nevertheless provide a systematic route toward a more general calculation.

\subsubsection*{Bispectrum}

Given the strong effective degeneracy found in the primordial power spectrum, it is natural to ask whether the same conclusion holds for other primordial observables.
In particular, the CMB bispectrum has received considerable attention as a complementary probe of primordial physics \cite{01Komatsu,08Fergusson,09Senatore,15PlanckNG,18PlanckNG,25Jung}. The compensation by $A_{\rm s}$ and $n_{\rm s}$ does not necessarily extend to the full momentum dependence of higher-point functions, so the bispectrum and higher-order correlators \cite{03Maldacena,08Holman} may provide additional sensitivity to the cutoff.

Interestingly, accessing constraints from the bispectrum also requires going to higher order, but in the cosmological perturbations themselves.
This follows from two observations:
First, at leading order in cosmological perturbation, the scalar and tensor perturbations propagate freely and as such do not generate any primordial non-Gaussianity.
Second, a sharp covariant spectral cutoff does not generate any non-Gaussianity if the original three-point function is itself vanishing.
This follows from a straightforward generalization of the argument presented in \cite[App.~A]{23Chatwin-Davies}; there, it was established that implementing a sharp covariant cutoff via path integrals (Eq.~\eqref{eq:GF_PI_cutoff}) is equivalent to implementing the cutoff via spectral projections (Eq.~\eqref{eq:GF-corrected}).
For the three-point function defined with a path integral as
\begin{equation} \label{eq:3point-PI}
    iG_{(3)}(x_1,x_2,x_3) \coloneqq  \frac{\int \mathcal{D}\phi \, \phi(x_1) \phi(x_2) \phi(x_3) e^{iS[\phi]}}{\int \mathcal{D}\phi \, e^{iS[\phi]}} \, ,
\end{equation}
analogous reasoning leads to the conclusion that restricting the domain of path-integration to the space of covariantly bandlimited fields, $B_M(\Omega)$, is tantamount to acting with spectral projectors on the three hanging indices of $G_{(3)}$:
\begin{align}
    \nonumber
    G^\Omega_{(3)}(x_1,&x_2,x_3) = \int \dee x_1' \dee x_2' \dee x_3' ~G_{(3)}(x_1',x_2',x_3') \\
    \label{eq:3point-proj}
    &\times P_\Omega(x_1,x_1') P_\Omega(x_2,x_2') P_\Omega(x_3,x_3')
\end{align}
Therefore, if $G_{(3)}(x_1,x_2,x_3)$ vanishes, then so too does $G^\Omega_{(3)}(x_1,x_2,x_3)$.

At higher orders in cosmological perturbation, gravitational interactions can couple different modes and produce a nontrivial three-point function \cite{02Acquaviva,03Maldacena,Cheung2008}.
This is a minimal, single-field setting in which $\Omega$ would produce a nontrivial signal in the bispectrum.
However, a new challenge emerges; namely, that covariant sampling and the theory of covariantly bandlimited fields are largely undeveloped once the field is assumed interacting \cite{20Pye}.
In concrete terms, the path integral prescription \eqref{eq:3point-PI} is fully general and continues to hold, even for interacting theories.
That Eq.~\eqref{eq:3point-proj} follows, however, is no longer immediate.
Extending the theory of covariantly bandlimited fields to three-point functions in interacting theories is an interesting mathematical direction that we leave to future work.

\subsubsection*{Further directions and outlook}

Beyond the model that we studied in this work and the possibilities that we raised in this Discussion, there are still numerous further directions to consider.
We focused our attention on single-field inflation models, but extending our methods to multi-field models is a physically relevant direction \cite{02Lyth,10Chen,12Senatore_EFT}.
Alongside the bispectrum, multi-field inflation provides additional motivation for advancing the sampling theory of covariantly bandlimited interacting fields.
Within our model, we also did not vary the vacuum state of the field \cite{02Danielsson}.
Since the choice of vacuum state influences the choice of self-adjoint extension of the d'Alembertian, and hence its spectrum, we generically expect that cutoff-induced corrections could be sensitive to this choice as well.

We may also envision asking what influence a covariant, Planck-scale, natural ultraviolet cutoff has beyond the inflationary regime.
For instance, while a period of slow-roll inflation is strikingly robust against such a cutoff---even as the cutoff approaches the Hubble scale---it would be surprising if this robustness extended into later epochs, such as reheating.

In closing, the spirit of the program that we follow here is to use general relativistic covariance as a guiding principle for modeling quantum gravitational physics below a natural ultraviolet cutoff scale.
Within the very early universe, our results suggest that covariance only reinforces the robustness of the inflationary paradigm.
From an information-theoretic perspective, it appears that the predictions of inflation are robust to an almost total freeze-out of the inflaton's bandwidth.
It is perhaps befitting that unwinding the source of this robustness may yet reveal information about the ultraviolet physics of inflation.

\section*{Acknowledgements}
We would like to thank Stephon Alexander, Mark Halpern, Lukas Hergt, Petar Simidzija, and Mark Van Raamsdonk for helpful discussions and feedback on this work.
RYW acknowledges support through the Canada Graduate Research Scholarship -- Doctoral program (CGRS D) from the Natural Sciences and Engineering Research Council of Canada (NSERC).
A.K. acknowledges generous support from the Dieter Schwarz Foundation and a Discovery Grant from NSERC.
A.K. is also supported in part by the Perimeter Institute, which is supported in part by the Government of Canada through the Department of Innovation, Science and Economic Development Canada and by the Province of Ontario through the Ministry of Economic Development, Job Creation and Trade.

We acknowledge the use of Claude Opus 4.8 and 5 for assistance with code and for producing figures, as well as ChatGPT 5.6 and 6 for assistance with the Green–Lagrange boundary-form formalism presented in App. \ref{ssec:green-lagrange}.
The authors assume full responsibility for the content of this manuscript.

\appendix

\section{The Regularized Mode Projection}
\label{app:hadamard}

As discussed in Sec.~\ref{sec:exact-ah}, the continuum coefficient $\langle\varphi_q,\chi_0\rangle$, which formally projects the continuous eigenfunction onto the non-normalizable second zero mode, does not converge as a conventional Riemann integral. We therefore make precise the generalized interpretation of this coefficient stated in Eq.~\eqref{eq:cont-pairing}.

According to Eqs.~\eqref{eq:phiq}, \eqref{eq:chi0}, and \eqref{eq:formal-pairing}, we have that
\begin{align}
\langle \varphi_q,\chi_0\rangle
&=
\int_{-\infty}^{0}\dee\eta\,
a^4(\eta)\,
\varphi_q(\eta)\chi_0(\eta)
\nonumber\\
&=
\sqrt{\frac{3}{2}q\tanh(\pi q)}
\bigg[
\sech\!\left(\frac{\pi q}{2}\right)
\Re\,\mathcal J(iq)\nonumber\\
&\qquad-
\csch\!\left(\frac{\pi q}{2}\right)
\Im\,\mathcal J(iq)
\bigg],
\label{eq:cont-pairing-formal}
\end{align}
where the nontrivial integral is
\begin{align}
\mathcal J(\mu)
\equiv
\int_0^\infty \frac{\dee x}{x}\,
J_\mu(x)J_{-3/2}(x).
\label{eq:Jmu-def}
\end{align}
For $\mu=iq$, Eq.~\eqref{eq:Jmu-def} does not converge at the lower endpoint $x=0$. It therefore requires a regularization prescription to assign a well-defined value to $\mathcal J(iq)$.

We establish our regularization scheme in three equivalent ways.
First, we evaluate $\mathcal J(\mu)$ in a domain where the integral converges ordinarily and analytically continue the resulting expression to $\mu=iq$.
Second, we show that the same value can be obtained from the Hadamard finite part of the endpoint-divergent integral. Finally, we recover the same continuum coefficient directly from the Green--Lagrange boundary identity from the more general viewpoint of Sturm-Liouville operators.
Together, these three prescriptions make our result in Eq.~\eqref{eq:cont-pairing} precise and unambiguous.

\subsection{Analytic continuation}

Eq.~\eqref{eq:Jmu-def} is a Weber--Schafheitlin integral. For $\Re\,\mu>3/2$, it converges to \cite[\href{https://dlmf.nist.gov/10.22.E57}{Eq.~10.22.57}]{NIST:DLMF}
\begin{align}
\mathcal J(\mu)
={}&
W(\mu)
\equiv
\frac{
\cos\!\left[\frac{\pi}{2}\left(\mu+\frac12\right)\right]
}{
\frac{\pi}{2}\left(\mu^2-\frac94\right)
}\,.
\label{eq:Jmu-convergent}
\end{align}
The integral defining $\mathcal J(\mu)$ in Eq.~\eqref{eq:Jmu-def} is analytic on the half-plane $\Re\,\mu>3/2$, while the closed-form function $W(\mu)$ is analytic on the larger domain
$\mu\in\mathbb C\setminus\{3/2\}$, with a simple pole at $\mu=3/2$ and a removable pole at $\mu = -3/2$. Since $W(\mu)$ agrees with
$\mathcal J(\mu)$ throughout the domain of ordinary convergence, it provides an analytic continuation of $\mathcal J(\mu)$ to all $\mu\in\mathbb C\setminus\{3/2\}$:
\begin{align}
\mathcal J_{\rm AC}(\mu)
\coloneqq W(\mu)\,.
\label{eq:Jmu-AC}
\end{align}
By the identity theorem, this continuation is unique. 

Substituting $\mu=iq$ into Eq.~\eqref{eq:Jmu-AC} gives
\begin{align}
\mathcal J_{\rm AC}(iq)
&=
\frac{-\sqrt{2}}
{\pi\left(q^2+\frac94\right)}
\left[
\cosh\!\left(\frac{\pi q}{2}\right)
-i\sinh\!\left(\frac{\pi q}{2}\right)
\right]\,.
\end{align}
Inserting its real and imaginary parts into
Eq.~\eqref{eq:cont-pairing-formal} then yields our Eq.~\eqref{eq:cont-pairing}.

\subsection{Hadamard finite part}

We now show that the analytic continuation in Eq.~\eqref{eq:Jmu-AC} is equivalent to the Hadamard finite part of the divergent integral, where the diverging part of the integrand at the end point is explicitly subtracted~\cite{89Estrada}.

For $\epsilon>0$, define
\begin{align}
\mathcal J_\epsilon(\mu) =
\int_\epsilon^\infty \frac{\dee x}{x}\,
J_\mu(x)J_{-3/2}(x)\,.
\label{eq:Jmu-epsilon}
\end{align}
From the small-$x$ expansion of the Bessel function
\cite[\href{https://dlmf.nist.gov/10.7.E3}{Eq.~10.7.3}]{NIST:DLMF} of order $\mu\notin\{-1,-2,\ldots\}$
\begin{align}
J_\mu(x)
&=
\frac{1}{\Gamma(\mu+1)}
\left(\frac{x}{2}\right)^\mu
\left[1+O(x^2)\right]\,,
\end{align}
we have
\begin{align}
&\frac{1}{x}J_\mu(x)J_{-3/2}(x)=
c(\mu)x^{\mu-5/2}
+x^\mu O(x^{-1/2})\,,
\end{align}
where $c(\mu)=-\sqrt{2/\pi}/(2^\mu\Gamma(\mu+1))$. The leading-order term contains the divergent endpoint contribution
\begin{align}
\int_\epsilon^1 \dee x\,
c(\mu)x^{\mu-5/2}
=
\frac{c(\mu)}{\mu-\frac32}
-
\frac{c(\mu)}{\mu-\frac32}
\epsilon^{\mu-3/2}\,.
\label{eq:Jmu-divergent-piece}
\end{align}

For $\Re\mu>-1/2$ (so that the subleading $x^{\mu-1/2}$ term is convergent), the Hadamard finite part is defined by subtracting this explicitly divergent endpoint contribution before taking the limit
\begin{align}
\mathcal J_{\rm FP}(\mu)
&\coloneqq
\lim_{\epsilon\to0^+}
\left[
\mathcal J_\epsilon(\mu)
+
\frac{c(\mu)}{\mu-\frac32}\,
\epsilon^{\mu-\frac32}
\right]\,.
\label{eq:Jmu-FP}
\end{align}

We next show the Hadamard finite part is equivalent to the regularized result from analytical continuation. Taking the limit, Eq.~\eqref{eq:Jmu-FP} reads
\begin{align}
\mathcal J_{\rm FP}(\mu)&=\int_0^1 \dee x
\left[
\frac{J_\mu(x)J_{-3/2}(x)}{x}
-
c(\mu)x^{\mu-5/2}
\right]
\nonumber\\
&\quad+
\frac{c(\mu)}{\mu-\frac32}
+
\int_1^\infty \frac{\dee x}{x}\,
J_\mu(x)J_{-3/2}(x)\,.
\label{eq:Jmu-FP-result}
\end{align}
For $\Re\,\mu>3/2$, the original integral converges ordinarily, and Eq.~\eqref{eq:Jmu-FP-result} is simply obtained by adding and subtracting the same endpoint term. Hence
\begin{align}
\mathcal J_{\rm FP}(\mu)
=
\mathcal J(\mu)
=
W(\mu)\,; ~ \Re \mu > 3/2.
\end{align}
By uniqueness of analytic continuation, we then have
\begin{align}
\mathcal J_{\rm FP}(iq)
=
\mathcal J_{\rm AC}(iq)
=
W(iq)\,.
\label{eq:FP-equals-AC}
\end{align}

\subsection{Green--Lagrange boundary form}
\label{ssec:green-lagrange}

The continuum projection in Eq.~\eqref{eq:cont-pairing-formal} can also be characterized directly from the boundary structure of the underlying Sturm-Liouville operator. This provides an intrinsic definition of the generalized spectral coefficient that does not directly rely on regularizing its formally divergent bulk integral. The relevant framework is the Lagrange boundary form for singular Sturm-Liouville operators \cite{68Naimark,87Weidmann,05Zettl}.

Consider the Sturm-Liouville differential expression
\begin{align}
\mathcal L f\equiv
\frac{1}{w(\eta)}
\left[-\frac{\dee}{\dee\eta}
\left(
p(\eta)\frac{\dee f}{\dee\eta}
\right)
+
V(\eta)f
\right],
\label{eq:SL-general}
\end{align}
with Lagrange boundary form
\begin{align}
[u,v](\eta)
\equiv
p(\eta)
\left[u'(\eta)v(\eta)-u(\eta)v'(\eta)\right].
\label{eq:lagrange-form-general}
\end{align}
For $\mathcal L u_0=0$ and
$\mathcal L f_\lambda=\lambda f_\lambda$, Green's identity gives
\begin{align}
\lambda
\int_{\eta_1}^{\eta_2}
\dee\eta\,
w(\eta)u_0(\eta)f_\lambda(\eta)
=
[u_0,f_\lambda](\eta_2)
-
[u_0,f_\lambda](\eta_1).
\label{eq:green-general}
\end{align}

At a singular limit-circle endpoint $\eta_*$, the ordinary endpoint values
$f(\eta_*)$ and $(pf')(\eta_*)$ need not exist. Following Refs.~\cite{92Niessen,05Zettl,20Gesztesy}, one instead introduces generalized
boundary values through a normalized reference pair. Choose two linearly independent, real reference solutions $\theta(\eta)$ and $\phi(\eta)$ at some fixed, real parameter $\lambda_{\rm ref}$ with $\mathcal L\theta=\lambda_{\rm ref}\theta$ and $\mathcal L\phi=\lambda_{\rm ref}\phi$, normalized such that
\begin{align}
[\theta,\phi]=1.
\label{eq:boundary-pair-normalization}
\end{align}
For non-oscillatory endpoints these may be chosen as the principal and non-principal solutions \cite{92Niessen,20Gesztesy}; here we keep the general normalized-pair construction, appropriate also for the oscillatory endpoint encountered below.

The generalized boundary values can then be defined by
\begin{align}
f_*^{(0)}
&\equiv
-\lim_{\eta\rightarrow\eta_*}
[\phi,f](\eta),
\nonumber\\
f_*^{(1)}
&\equiv
\lim_{\eta\rightarrow\eta_*}
[\theta,f](\eta).
\label{eq:generalized-boundary-values}
\end{align}
Thus, even when the ordinary endpoint values $f(\eta_*)$ and $(pf')(\eta_*)$ do not exist, the two finite quantities $f_*^{(0)}$ and $f_*^{(1)}$ supply the boundary coordinates needed to evaluate the endpoint form and impose the self-adjoint boundary condition. We define the generalized boundary form at $\eta_*$ by
\begin{align}
[u,v]_{\rm G}(\eta_*)
&\equiv
u_*^{(0)}v_*^{(1)}
-
u_*^{(1)}v_*^{(0)}.
\label{eq:generalized-lagrange-form}
\end{align}
When the ordinary endpoint limit exists, this agrees with
$\lim_{\eta\rightarrow\eta_*}[u,v](\eta)$.

For the de Sitter operator $\Box_k$ given in Eq.~\eqref{eq:boxk}, the Sturm-Liouville coefficients are $w(\eta)=(H\eta)^{-4}$ and $p(\eta)=(H\eta)^{-2}$ such that
\begin{align}
[u,v](\eta)
=
\frac{1}{H^2\eta^2}
\left[
u'(\eta)v(\eta)
-
u(\eta)v'(\eta)
\right].
\label{eq:ds-lagrange-form}
\end{align}
The endpoint $\eta=0$ is limit-point, whereas $\eta=-\infty$ is an oscillatory limit-circle endpoint. Equivalently, the associated symmetric operator has deficiency indices $(1,1)$ and therefore admits a one-parameter family of self-adjoint realizations \cite{23Chatwin-Davies}. The freedom in the self-adjoint realization is carried by a single generalized boundary condition at $\eta=-\infty$.

For this endpoint, a convenient reference pair is provided by the two zero-mode solutions reviewed in Sec.~\ref{sec:exact}. Using
\begin{align}
[\chi_0,\psi_0]
=
-\frac{6H^2}{\pi}\,,
\label{eq:zero-model-normalization}
\end{align}
we choose
\begin{align}
\phi(\eta)
&=
\psi_0(\eta),
&
\theta(\eta)
&=
-\frac{\pi}{6H^2}\chi_0(\eta),
\label{eq:ds-boundary-pair}
\end{align}
so that $[\theta,\phi]=1$. The corresponding generalized boundary coordinates at $\eta=-\infty$ are
\begin{align}
f_{-\infty}^{(0)}
&=
-\lim_{\eta\rightarrow-\infty}
[\psi_0,f](\eta),
\nonumber\\
f_{-\infty}^{(1)}
&=
-\frac{\pi}{6H^2}
\lim_{\eta\rightarrow-\infty}
[\chi_0,f](\eta).
\label{eq:ds-generalized-boundary-values}
\end{align}

The Bunch-Davies self-adjoint realization contains $\psi_0$ \cite{23Chatwin-Davies}. Since $\phi=\psi_0$, the corresponding boundary condition at $\eta=-\infty$ is simply
\begin{align}
f_{-\infty}^{(0)}=0.
\label{eq:BD-boundary-condition}
\end{align}
The complementary boundary coordinate can be written as the functional
\begin{align}
\beta_{\chi_0}[f]
\equiv
\frac{6H^2}{\pi}f_{-\infty}^{(1)}
=
-\lim_{\eta\rightarrow-\infty}
[\chi_0,f](\eta).
\label{eq:chi-boundary-functional}
\end{align}

For a nonzero spectral mode $f_\lambda$, Green's identity of Eq.~\eqref{eq:green-general} then motivates the boundary-form definition
\begin{align}
\langle f_\lambda,\chi_0\rangle_{\rm G}
\equiv
\frac{\beta_{\chi_0}[f_\lambda]}{\lambda}.
\label{eq:boundary-spectral-coefficient}
\end{align}
This is the generalized boundary counterpart of the formal projection in Eq.~\eqref{eq:cont-pairing-formal}.

For the continuum mode $\varphi_q$, direct evaluation of the boundary limit gives
\begin{align}
\beta_{\chi_0}[\varphi_q]
=
-\frac{2H^2}{\pi}
\sqrt{3q\tanh(\pi q)}.
\label{eq:chi-boundary-continuum}
\end{align}
Using
\begin{align}
\lambda_q
=
H^2
\left(
\frac94+q^2
\right),
\end{align}
we therefore obtain
\begin{align}
\langle\varphi_q,\chi_0\rangle_{\rm G}
=
-\frac{
2\sqrt{3q\tanh(\pi q)}
}{
\pi\left(\frac94+q^2\right)
}.
\label{eq:cont-pairing-green}
\end{align}

The formal pairing with $\chi_0$ instead diverges at the opposite endpoint, $\eta=0$. On a regulated interval, Green's identity expresses the formal integral as the difference of the two ordinary boundary terms. The $\eta\rightarrow-\infty$ term approaches the finite boundary functional $\beta_{\chi_0}$ above, whereas the singular $\eta\rightarrow0$ contribution is precisely the part removed by the Hadamard finite part. The remaining finite contribution therefore yields
\begin{align}
\langle\varphi_q,\chi_0\rangle_{\rm FP}
=\langle\varphi_q,\chi_0\rangle_{\rm G}\,.
\label{eq:green-equals-FP}
\end{align}

\section{Action of the Hermitian propagator}
\label{app:GFh-action}

We now derive Eq.~\eqref{eq:GFh-action} directly from the Bunch-Davies Hermitian propagator. The calculation verifies the inverse action on the nonzero spectrum and determines the additional contribution proportional to the zero mode.

For a nonzero eigenfunction $f_\lambda$, substituting Eq.~\eqref{eq:GFh-zero-modes} and splitting the integration domain at $\xi=\eta$ gives
\begin{align}
(G_F^{\rm h}f_\lambda)(\eta)
=
\frac{\pi}{12H^2}
\left[
\chi_0(\eta)K_{\psi_0}(\eta)
-
\psi_0(\eta)K_{\chi_0}(\eta)
\right],
\label{eq:GFh-Ku}
\end{align}
where, for $u\in\{\psi_0,\chi_0\}$, we have introduced
\begin{align}
K_u(\eta)
\equiv
\left[
\int_{-\infty}^{\eta}
-
\int_{\eta}^{0}
\right]
\dee\xi\,
a^4(\xi)u(\xi)f_\lambda(\xi)\,.
\label{eq:Ku-def}
\end{align}
The integrals involving $\chi_0$ are understood in the regularized sense established in App.~\ref{app:hadamard}.

Applying Green's identity \eqref{eq:green-general} to the two subintervals, we obtain
\begin{align}
K_{\psi_0}(\eta)
&=
\frac{2}{\lambda}
[\psi_0,f_\lambda](\eta),
\nonumber\\
K_{\chi_0}(\eta)
&=
\frac{2}{\lambda}
[\chi_0,f_\lambda](\eta)
+
\langle f_\lambda,\chi_0\rangle\,,
\label{eq:Ku-boundary}
\end{align}
in the Lagrange boundary form \eqref{eq:lagrange-form-general}. Here we have used the orthogonality relation $\langle f_\lambda,\psi_0\rangle=0$ and the generalized boundary representation of $\langle f_\lambda,\chi_0\rangle$ in
Eq.~\eqref{eq:boundary-spectral-coefficient}.

Substituting these expressions into Eq.~\eqref{eq:GFh-Ku} gives
\begin{align}
(G_F^{\rm h}f_\lambda)(\eta)
={}&
\frac{\pi}{6H^2\lambda}
\left\{
\chi_0(\eta)[\psi_0,f_\lambda](\eta)
-
\psi_0(\eta)[\chi_0,f_\lambda](\eta)
\right\}
\nonumber\\
&-
\frac{\pi}{12H^2}
\langle f_\lambda,\chi_0\rangle
\psi_0(\eta).
\end{align}
Using the zero-mode normalization \eqref{eq:zero-model-normalization}, we can simplify
\begin{align}
\chi_0[\psi_0,f_\lambda]
-
\psi_0[\chi_0,f_\lambda]
&=
-[\chi_0,\psi_0]f_\lambda
=
\frac{6H^2}{\pi}f_\lambda\,,
\end{align}
and obtain Eq.~\eqref{eq:GFh-action}. The first term gives the inverse-eigenvalue contribution, while the second term lies in the zero eigenspace of $\Box_k$. The latter is not fixed by the inverse relation alone, but is determined by the explicit Bunch-Davies propagator.

\bibliography{refs.bib}

\end{document}